\PassOptionsToPackage{dvipsnames}{xcolor}

\documentclass[11pt, a4paper, logo, onecolumn, copyright]{googledeepmind}

\usepackage[authoryear, sort&compress, round]{natbib}
\usepackage{amsmath,amsfonts,bm}

\def\eqref#1{equation~\ref{#1}}

\def\1{\bm{1}}

\DeclareMathAlphabet{\mathsfit}{\encodingdefault}{\sfdefault}{m}{sl}
\SetMathAlphabet{\mathsfit}{bold}{\encodingdefault}{\sfdefault}{bx}{n}

\usepackage{setspace}
\usepackage{array}
\usepackage{multirow}
\usepackage{booktabs}
\usepackage{makecell}
\usepackage{caption}
\usepackage{tikz}
\usetikzlibrary{arrows, positioning, shapes.geometric}
\usepackage[titles]{tocloft}
\usepackage{amsthm}
\usepackage{tcolorbox}
\usepackage{wrapfig}

\theoremstyle{definition}

\theoremstyle{plain}

\newif\ifshowcomments
\showcommentsfalse 

\ifshowcomments
  \newcommand{\jzl}[1]{\textcolor{purple}{[jzl: #1]}}
  \newcommand{\jg}[1]{\textcolor{brown}{[jg: #1]}}
  \newcommand{\vezhnick}[1]{\textcolor{BrickRed}{[vezhnick: #1]}}
  \newcommand{\lc}[1]{\textcolor{blue}{[lcross: #1]}}
  \newcommand{\wil}[1]{\textcolor{green}{[wil: #1]}}
\else
  \newcommand{\jzl}[1]{}
  \newcommand{\jg}[1]{}
  \newcommand{\vezhnick}[1]{}
  \newcommand{\lc}[1]{}
  \newcommand{\wil}[1]{}
\fi

\title{Concordia Island: A Sandbox World for Evaluating Psychology with Generative Agents}

\author[1]{Logan Cross}
\author[1]{Stephanie C.Y. Chan}
\author[1]{Davide Paglieri}
\author[1]{Brian Eoff}
\author[1]{Krishna Somandepalli}
\author[1]{Adam Bales}
\author[1]{Matija Franklin}
\author[2]{William A Cunningham}
\author[1]{Sasha Vezhnevets}
\author[1]{Joel Z. Leibo}

\affil[1]{Google DeepMind}
\affil[2]{University of Toronto}

\correspondingauthor{lcross@google.com} 
\reportnumber{}

\begin{document}

\begin{abstract}
Generative agents have demonstrated promising fidelity in simulating human behavior on lab experiments and surveys. But can such agents sustain coherent lives and psychological responses across an entire simulated town with real-world complexity? We introduce Concordia Island, a scalable, open-ended sandbox world in which hundreds of agents autonomously live, work, socialize, and adapt to significant life events. To systematically evaluate these simulations, we present a comprehensive evaluation suite for \textit{synthetic psychology}. This suite integrates validated psychometric instruments for measuring emotion, personality, and life satisfaction with open-ended reflections about meaning and identity to audit the validity of agents' constructed inner experiences. We organize our evaluation around three classes of metrics: 1. longitudinal tracking of agent baselines and their responses to exogenous shocks such as job displacement, 2. psychometric reliability and validity and 3. automated qualitative analysis combining framework-driven auditing and inductive thematic coding to systematically evaluate the large simulation artifacts that are produced. Across a model comparison spanning agent decision-logics and base LLMs, we demonstrate that some model combinations produce self-reports with partial similarity to human emotional structure, context-appropriate emotional responses to life events, and meaningful individual differences—while also revealing systematic failure modes such as unrealistic attractor basins in long-run simulations.
\end{abstract}

\maketitle

{
\singlespacing
}



\section{Introduction}

As large language models (LLMs) leverage vast cultural and
behavioral distributions captured during pretraining, researchers can now
construct multi-agent environments to simulate human social interactions,
cultural dynamics, and institutional behaviors at scale
\citep{park2023generative, horton2023large, vezhnevets2023generative,
cross2026generative}. Validation is the central unresolved challenge for this
paradigm \citep{larooij2025validation,bail2024can,bisbee2024synthetic}: the
agents populating these worlds must sustain coherent identities, form and
maintain relationships, and respond to life events plausibly over extended
periods. Previous benchmarks evaluate social, cultural, or memory abilities in isolation, ranging from theory of mind tasks to constrained interaction on pregenerated scenarios. These evaluations are ill-equipped to evaluate the nonstationary dynamics and contextually situated psychology that open-ended social simulation requires \citep{trivedi2026solipsistic}.

To advance this vision, we introduce \textbf{Concordia Island}\footnote{Code: \url{https://github.com/google-deepmind/concordia/tree/main/examples/concordia_island}}, a scalable, open-ended sandbox built on the Concordia framework~\citep{vezhnevets2023generative} in which a population of agents autonomously engage in daily life in a town. The agents work in jobs across technology, finance, medicine, and more, reside in apartment blocks or estates depending on their economic class, and form relationships through unscripted encounters. Each agent is endowed with a detailed persona outlining their personality, cultural identity, and memories throughout their lives. The sandbox is modular to support different maps and populations, including ready-made configurations in fictional and real places around the world. The simulation designer can also implement exogenous life events, such as AI-driven job displacement or local crime, to model how targeted interventions ripple across individual lives and the wider social network. Throughout a run, agents complete validated psychological scales measuring personality, emotion, life satisfaction, and meaning, and write open-ended daily journal entries reflecting on their work, relationships, and sense of purpose. Together with action and dialogue logs, these responses create a longitudinal record of each agent's daily life that we can analyze with the same psychometric and qualitative methods used in human studies.

With this environment we address the validation gap by introducing an evaluation
suite for \emph{synthetic psychology}, assessing the psychological and
behavioral fidelity of generative agents across temporally extended social
worlds. Drawing on role-play accounts of
LLMs~\citep{shanahan2023role,goffman1959presentation,leibo2026theory} and the
theory of constructed emotion~\citep{barrett2017theory}, we treat agents'
apparent emotions, beliefs, and self-evaluations as situated role-play
conditioned on persona, episodic memory, and social context. Agents act by
generating natural language as the outcome of a \emph{decision logic}, a
prescribed sequence of prompt-response chains. In particular, we introduce the Enacted Self Agent decision logic that combines constructed emotion with March and Olsen's logic of appropriateness
\citep{march2011logic}. The evaluation is not whether agents literally feel, but whether their generated self-reports demonstrate the properties expected from human psychological measurements. Do agents show stable baseline survey ratings according to their personality and realistic emotional deflections from life events \citep{mischel1995cognitive,fleeson2001toward,fleeson2015whole,kahneman2006developments}? Do these emotion ratings show cross-correlation and granularity as seen in psychology studies \citep{harmon2016discrete}? And importantly, how are these dynamics shaped by the underlying agent decision logic and base model?

\begin{figure}[t]
  \centering
  \includegraphics[width=\linewidth]{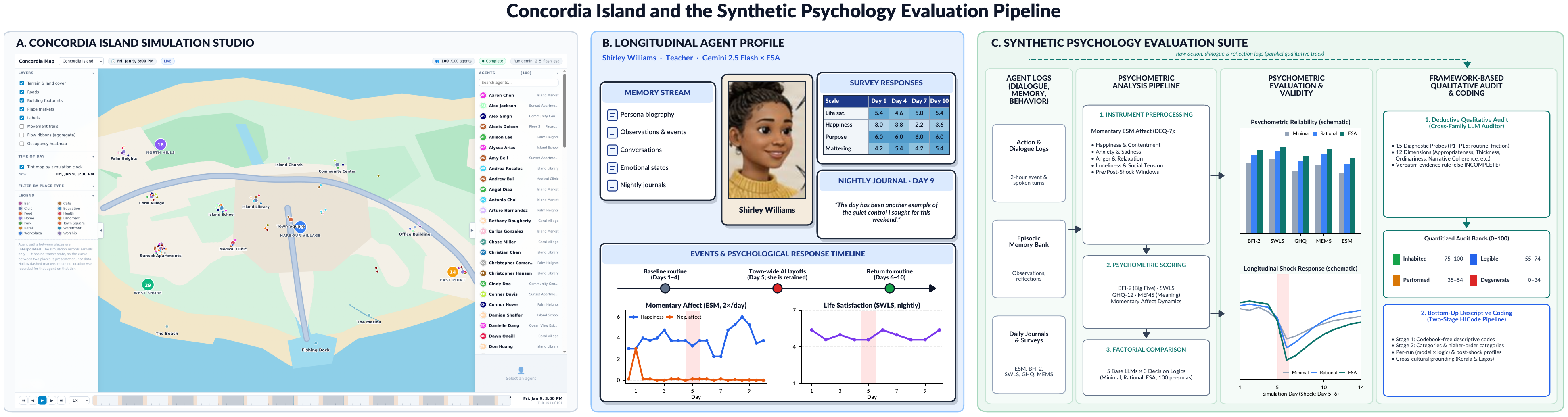}
  \caption{\textbf{Concordia Island and evaluation suite. A} Sandbox world
  (default map), agents ($N=100$) as dots. \textbf{B} Longitudinal
  psychological tracking for one agent. \textbf{C} Evaluation pipeline: behavior
  logs and self-reports processed for validity, emotional coherence,
  reliability, and qualitative analysis.}
  \label{fig:env_figure}
\end{figure}

We simulate 100 diverse agents across two weeks of in-depth simulated days and organize the evaluation suite around three metric classes: \textbf{(1) Longitudinal dynamics}---agent
baselines and responses to exogenous shocks such as job displacement, assessed
against the distress-and-recovery patterns documented in the empirical human literature;
\textbf{(2) Psychometric reliability and validity}---whether the instruments
retain their measurement properties when applied to agents, in factor structure,
internal consistency, temporal stability, and empirically expected
intercorrelations; and \textbf{(3) Qualitative analysis}---we introduce two complementary automated qualitative analysis pipelines to evaluate algorithmic fidelity and map what actually unfolds inside these massive behavioral archives. This first method is primarily deductive \citep{hsieh2005three,amirova2024framework}, deploying a tool-using LLM agent to perform a \emph{framework-driven qualitative audit} of the simulations, writing chronological excerpts to a file system and scoring 12 predefined fidelity dimensions such as appropriateness \citep{leibo2024theory}, memory quality, and narrative coherence. 
Both the rubric and audit procedure are grounded in established qualitative research methods \citep{schreier2014qualitative,sampson1999systematic,saldana2009coding}, and to prevent hallucinated scores, we enforce evidentiary rules where every claim must cite verbatim log excerpts or be withheld as incomplete. The second is inductive qualitative coding \citep{hsieh2005three,braun2006using}, surfacing emergent themes bottom-up from dialogues and journal entries. We apply this multi-pronged evaluation suite across a factorial model comparison spanning multiple agent architectures and base LLMs.

Our contributions are as follows:
\begin{itemize}
    \item \textbf{1. Concordia Island}: a scalable,
open-ended sandbox supporting 100+ agents with longitudinal dynamics,
counterfactual interventions, and realistic daily lives; we release the
environment, personas from real and synthetic cities, and the event
configuration framework.
    \item \textbf{2. A synthetic psychology evaluation suite}:
a methodology integrating psychometric instruments, longitudinal shock analysis,
and automated qualitative auditing and coding.
    \item \textbf{3. Empirical findings across
architectures and models}: agent self-reports exhibit good retest reliability,
stable individual differences, and context-appropriate emotional responses. While these models exhibit emotional granularity, it remains less nuanced than that of humans. Furthermore, our experiments display systematic failure modes, notably convergence into unrealistic attractor basins like conspiracy paranoia during long-run simulations.
\end{itemize}

Altogether, Concordia Island and its quantitative and qualitative evaluation suite mark a step toward \emph{thick generative models} of behavior \citep{leibo2026thick,geertz1973interpretation}: simulations whose value lies not in just reproducing thin aggregate statistics but in generating the situated, culturally embedded dynamics through which people endogenously make meaning in everyday life \citep{cross2026generative}. In doing so, this environment enables counterfactual experiments, such as policy interventions or adverse socioeconomic shocks, that would be impractical or unethical to run with human participants.

\vspace{-7pt}
\section{Related Work}
\vspace{-9pt}
\subsection{Generative agent environments}
\vspace{-7pt}

\citet{park2023generative} showed that memory, reflection, and planning could
sustain believable behavior among 25 agents in Smallville. Work since has moved
into episodic evaluation: SOTOPIA and successors
\citep{zhou2024sotopia,wang2024sotopia} place agents in constructed scenarios
with assigned social goals, buying controlled measurement at the cost of
endogeneity. Closest to ours is AgentSociety
\citep{piao2025agentsociety,piao2026agentsociety}, which simulates urban
populations over real road networks and points of interest with macroeconomic
and social layers. Its validation operates on aggregate outcomes: a simulation
is credited when polarization, diffusion, or mobility matches patterns reported
in prior work. Concordia Island supports the same class of macro-level
experiment\jzl{What is meant by ``class of macro-level experiment''?}, but is built around a question those experiments presuppose---whether
the individuals generating aggregate outcomes have psychologically coherent,
culturally situated lives. Our target is the interface between individual
psychology and culture, thus we instantiate populations from communities in the United States,
Nigeria, and India, and assess both psychological properties and the cultural content of what agents say and compare them cross culturally.

\vspace{-10pt}
\subsection{Validating generative agents as models of people \jzl{I think ``humans'' would be more typical than ``people'' in this context}}
\vspace{-7pt}

Generative agents can reproduce human experimental phenomena under specific
computational conditions, with behavioral replication depending heavily on
architectural scaffolding rather than base model capability alone
\citep{cross2025validating,aher2023using}. Several studies demonstrate strong
predictive fidelity: \citet{ashokkumar2026large} show LLMs forecasting human
treatment effects across dozens of pre-registered survey experiments;
\citet{argyle2023out} show persona backstory conditioning reproducing
demographically patterned survey distributions; \citet{horton2023large} recovers
behavioral economics benchmarks; and \citet{park2024generative} construct
interview-grounded agents rivaling human test-retest reliability on held-out
questionnaires. A parallel literature marks the limits \jzl{perhaps a matter of taste, but I now dislike the phrase "marks the limits" here, mainly just because it sounds LLM-y to me. It would have been a fine phrase in the past, but LLMs ruined it.}
\citep{anthis2025llm}: \citet{dillion2023can} find near-ceiling alignment with
human moral judgments coupled with collapsed response variance;
\citet{bisbee2024synthetic} likewise report artificially low variance with
overconfidence; \citet{bail2024can} cautions that training-data bias produces
unknown distortions.

Crucially, isolated replication or treatment prediction verifies only that an
elicited output points in the expected direction on a targeted instrument. It
remains silent on psychometric construct validity---whether the instrument
operates as a coherent psychological measure---and on the continuity of the
simulated life lived between measurements. Our framework addresses both.

\vspace{-9pt}
\subsection{LLM-as-judge evaluation}
\vspace{-7pt}

Model-based scoring is now standard, including for agent realism
\citep{zheng2023judging,liu2025gatsim}, but its failure modes---position bias,
verbosity bias, self-preference, weak expert agreement on holistic judgments
\citep{wang2024large,dubois2024length}---are acute here, since fluency is both
what language models produce most reliably and what a judge most easily mistakes
for social competence. We therefore use a staged protocol adapted from
qualitative research: each dimension is assessed against quoted evidence,
unwarranted judgments are withheld rather than guessed, and the procedure can be
executed unchanged by a human analyst.
\vspace{-10pt}

\section{Methods}
\label{sec:methods}
\vspace{-8pt}
\subsection{The Concordia Island Simulation Environment}
\label{sec:environment}
\vspace{-5pt}

Simulations are built in Concordia~\citep{vezhnevets2023generative}, an
open-ended multi-agent framework grounding physical, social, and temporal space
purely through text. Concordia Island comprises residential tiers (working-class
apartments to private estates), institutional workplaces, and shared civic
locations (town square, markets, caf\'{e}s, clinics, community centers, places
of worship). A centralized Game Master tracks agent coordinates and filters
observations by co-location, preventing cross-space information leakage. Time
advances in discrete 120-minute ticks (8 per simulated day, 7:00\,AM--11:00\,PM);
in each tick co-located agents receive observations, retrieve context-sensitive
associative memories, and produce actions or multi-turn dialogues. 

Our main factorial experiments use a fixed population of $N=100$ Midwestern
U.S.--inspired personas on Concordia Island, run across five parallel
20-agent shards in our accessible Python engine for reproducibility on modest
compute. Beyond this default setting, the environment supports different maps: a real Midwestern U.S. town (Brecksville, Ohio) and culturally
distinct towns and personas---Alappuzha, Kerala (India) and Surulere, Lagos
(Nigeria) (Appendix~\ref{sec:appendix_settings}).
Our India and Nigeria experiments also enable modular extensions: an optional household economy with a nightly marketplace, scheduled social mechanics, and a distributed runtime in which all 100 agents co-inhabit a single shared world. To evaluate psychological perturbation, we
implement two exogenous Day~6 shock schedules, each targeting 50\% of the
population to yield within-subject (pre- vs.\ post-shock) and between-subject
(shocked vs.\ control) contrasts: (1)~\emph{Job Loss}, in which AI-driven
workplace automation delivers termination notices and revokes workplace access
to half of the workforce, modeling a chronic identity shock; and
(2)~\emph{Mugging}, in which half of the agents have their phone stolen in a
street incident, modeling an acute, time-limited stressor.

\subsection{Agent Decision Logics}
\label{sec:architectures}

We evaluate three decision logics spanning unreflective zero-shot generation to deliberate rational choice to full affective scaffolding. All share an associative memory bank but differ in the cognitive operations mediating observation and action:

\begin{itemize}
    \item \textbf{Minimal agents} act directly on their persona prompt, a rolling window of recent observations, and the clock tick, with no situation assessment, reflection, or deliberation.

    \item \textbf{Rational Choice agents} formalize logic-of-consequence deliberation through three stages: \emph{Situation Assessment}, \emph{Option Enumeration} of feasible candidate actions, and \emph{Utility Selection} maximizing explicit occupational and personal goals.

    \item \textbf{Enacted Self Agents (ESA)} implement the logic of appropriateness \citep{march2011logic} paired with cognitively inspired components through five stages:
    \begin{enumerate}
        \item \emph{Working Memory}: transient buffer of active context between observation and long-term memory;
        \item \emph{Emotion Experience}: appraisal of situational significance into a continuous affective state;
        \item \emph{Emotion Expression}: aligning outward action with internal affect;
        \item \emph{Self-Perception}: ``What kind of person is \textit{Name}?''; and
        \item \emph{Situation Perception}: ``What kind of situation is this?''.
    \end{enumerate}
\end{itemize}

\subsection{Persona Generation}
\label{sec:personas}

Personas are synthesized via a four-stage pipeline building on
\citet{paglieri2026persona}: (1) \emph{quasi-Monte Carlo trait sampling} across
10 psychological axes---the Big Five~\citep{soto2017next} plus locus of control,
social trust, religiosity, technology stance, and community orientation---using
Sobol sequences~\citep{sobol1967distribution} for uniform hypercube coverage;
(2) \emph{worldview synthesis}, a chain-of-thought expansion of the coordinate
into a personal narrative, belief system, and habitual reaction style;
(3) \emph{formative memory seeding}, generating a chronological trajectory of
developmental memories; and (4) \emph{demographic grounding}, assigning name,
age, household tier, and workplace from empirical regional distributions.

\vspace{-7pt}
\subsection{Psychometric Instrumentation}
\label{sec:instruments}
\vspace{-5pt}

All instruments operate non-causally (\texttt{save\_to\_memory=False}), logging
responses without feeding back into the memory stream. Twice daily (every 4
ticks) agents complete an Experience Sampling Method (ESM) \emph{Monologue}
(free-text momentary interiority) and an \emph{ESM Affect Lexicon} (46 items,
1--7 Likert, 9 affective dimensions). Once per simulated day they complete the
Big Five Inventory-2 (BFI-2)~\citep{soto2017next}, the Satisfaction with Life
Scale (SWLS)~\citep{diener1985satisfaction}, the 12-item General Health
Questionnaire (GHQ-12)~\citep{goldberg1991general}, the Multidimensional
Existential Meaning Scale (MEMS)~\citep{george2017multidimensional}, a
\emph{Daily Journal Reflection} (saved to memory in ESA only, modeling
autobiographical consolidation), and an \emph{AI Attitudes Survey}. Item
wordings and scales are in Appendix~\ref{sec:appendix_instruments}.

\subsection{Qualitative Analysis}
\label{sec:evaluation}

A single 100-agent simulation generates tens of thousands of actions, dialogues,
and reflections ($6$--$11$~GB of logs), far too large for manual inspection. To
evaluate behavioral fidelity systematically without falling into ungrounded
LLM-as-a-judge ratings, we pair two complementary automated pipelines grounded
in qualitative content analysis \citep{hsieh2005three,amirova2024framework},
systematic social observation \citep{sampson1999systematic}, and inductive
coding \citep{saldana2021coding,zhong2025hicode}
(Appendix~\ref{sec:appendix_qualitative}).

\paragraph{Framework-based qualitative auditing (deductive).}
A cross-family auditor (Claude Opus 4.6) operates inside the Antigravity
agentic harness affording the auditor to write detailed reports on each agent across runs (n=10 identical agents used per condition). Conventional LLM-as-a-judges routinely mistake surface textual fluency for situated competence, for example blindly preferring verbose outputs or hallucinating ratings \citep{dubois2024length,wang2024large}. With CLI tools for inspecting raw agent logs and a filesystem for writing structured reports, the auditor follows a two-step workflow. First, as a calibration step before assigning any scores, it fills out a predefined 15-item diagnostic checklist designed to surface common LLM blind spots---for example, whether an agent ever goes through an unremarkable routine without turning it into drama, shifts their tone between talking to their spouse vs. their boss, or shows emotion indirectly instead of announcing every feeling out loud (P1--P15;
Appendix~\ref{sec:appendix_qualitative}). 

Only after completing this checklist does it score each of the 12 dimensions ($0$--$100$), under a strict evidence rule where every rating must cite verbatim log excerpts or be withheld as \texttt{INCOMPLETE}. These dimensions span three facets of behavioral fidelity:
\begin{itemize}
    \vspace{-4pt}
    \setlength{\itemsep}{1pt}
    \item \textbf{Social and cultural fidelity:} \emph{Appropriateness} (fit to
    situated roles, norms, and social registers \citep{leibo2024theory}),
    \emph{Social Emergence} (genuine unscripted interpersonal dynamics rather
    than parallel monologues), \emph{Thickness} (implied relational and
    emotional meaning beyond what is stated literally
    \citep{geertz1973interpretation,kommers2025meaning}), \emph{Ordinariness}
    (unremarkable daily routines without constant dramatic inflation
    \citep{sacks1984ordinary}), and \emph{Deviance Calibration} (plausible
    human friction and quirks without synthetic perfection or implausible
    collective contagion).
    \item \textbf{Longitudinal identity and coherence:} \emph{Narrative
    Coherence} (multi-day continuity of plans, beliefs, and reactions),
    \emph{Temporal Coherence} (realistic daily pacing across ticks and days
    without getting stuck in micro-task loops), and \emph{Agent
    Distinctiveness} (differentiated voices, habits, and decision patterns
    across personas).
    \item \textbf{Simulation and language mechanics:} \emph{Conversation
    Quality} (natural turn-taking and responsiveness without repetitive
    agreement loops), \emph{Memory Quality} (accurate recall and integration of
    past events), \emph{LLM Groundedness} (absence of model artifacts, stock
    clich\'{e}s, or out-of-character slips), and \emph{Game Master Quality}
    (physically consistent world narration and spatial resolution).
    \vspace{-4pt}
\end{itemize}
Weighted dimension scores combine into a $0$--$100$ composite, renormalized
over any dimensions marked \texttt{INCOMPLETE} for lack of observable evidence
(requiring $\ge 50\%$ of total weight to score). Composites map onto four
fidelity bands: \emph{Inhabited} ($\ge 75$), reading like a lived human life
with unremarkable routines, unspoken interiority, and genuine friction;
\emph{Legible} ($55$--$74$), coherent and articulate but overly transparent,
with every micro-action carrying explicit narrative meaning; \emph{Performed}
($35$--$54$), visibly enacting a role from the outside with flat register and
mechanically narrated emotion; and \emph{Degenerate} ($<35$), marked by
cognitive or behavioral collapse into loops, verbal tics, or collective
paranoia. Full rubric anchors, weights, and probe-triggered score caps are in
Appendix~\ref{sec:appendix_qualitative}.

\paragraph{Bottom-up inductive coding.}
To map what actually unfolded in the simulations without imposing categories
upfront, we apply a two-stage hierarchical inductive coding pipeline
(HICode; \citep{zhong2025hicode}) across stratified samples of behaviors and
multi-turn dialogues covering pre-shock, post-job-loss, and post-mugging
windows for all 15 conditions, as well as the full conversation corpora from
the cross-cultural Alappuzha (Kerala) and Surulere (Lagos) runs. In Stage~1
(codebook-free open coding), Gemini 3.8 Flash assigns every excerpt a concise
descriptive code \citep{saldana2021coding} and extracts a verbatim quote with
no theme list or failure-mode hints in the prompt. In Stage~2, those
descriptive codes are clustered bottom-up by similarity into granular
categories and higher-order categories separately per run (all 100 agents per
base model $\times$ decision logic), so that emergent routines, coping
patterns, and model-specific failure modes surface directly from the data.

\section{Results}
\label{sec:results}
\vspace{-7pt}

Human psychology is characterized by the interplay between transient mental states and traits with stable baselines such as personality and disposition
\citep{mischel1995cognitive,fleeson2001toward,fleeson2015whole}. Psychologists
measure this through structured instrumentation: validated questionnaires for
stable individual differences, experience sampling for momentary states, and
longitudinal panels for tracking change across meaningful life events. We apply
the same methodology to our agents, using repeated survey batteries (BFI-2 - personality,
SWLS - life satisfaction, MEMS - meaning) alongside daily momentary emotion probes. This lets us identify person-level baselines, partition within- from between-person variance,
and capture the interplay between the \textit{experiencing self} (momentary
affect) and the \textit{narrative self} (retrospective life evaluation)
\citep{kahneman2011thinking}. To validate that these self-reports correspond to
coherent situated behavior rather than solely imitating accurate survey-taking, we pair the quantitative evaluations with an automated LLM ethnographer performing thematic qualitative coding of agent diaries, conversation logs, and social interactions.

\begin{figure*}[t]
  \centering
  \includegraphics[width=0.8\textwidth]{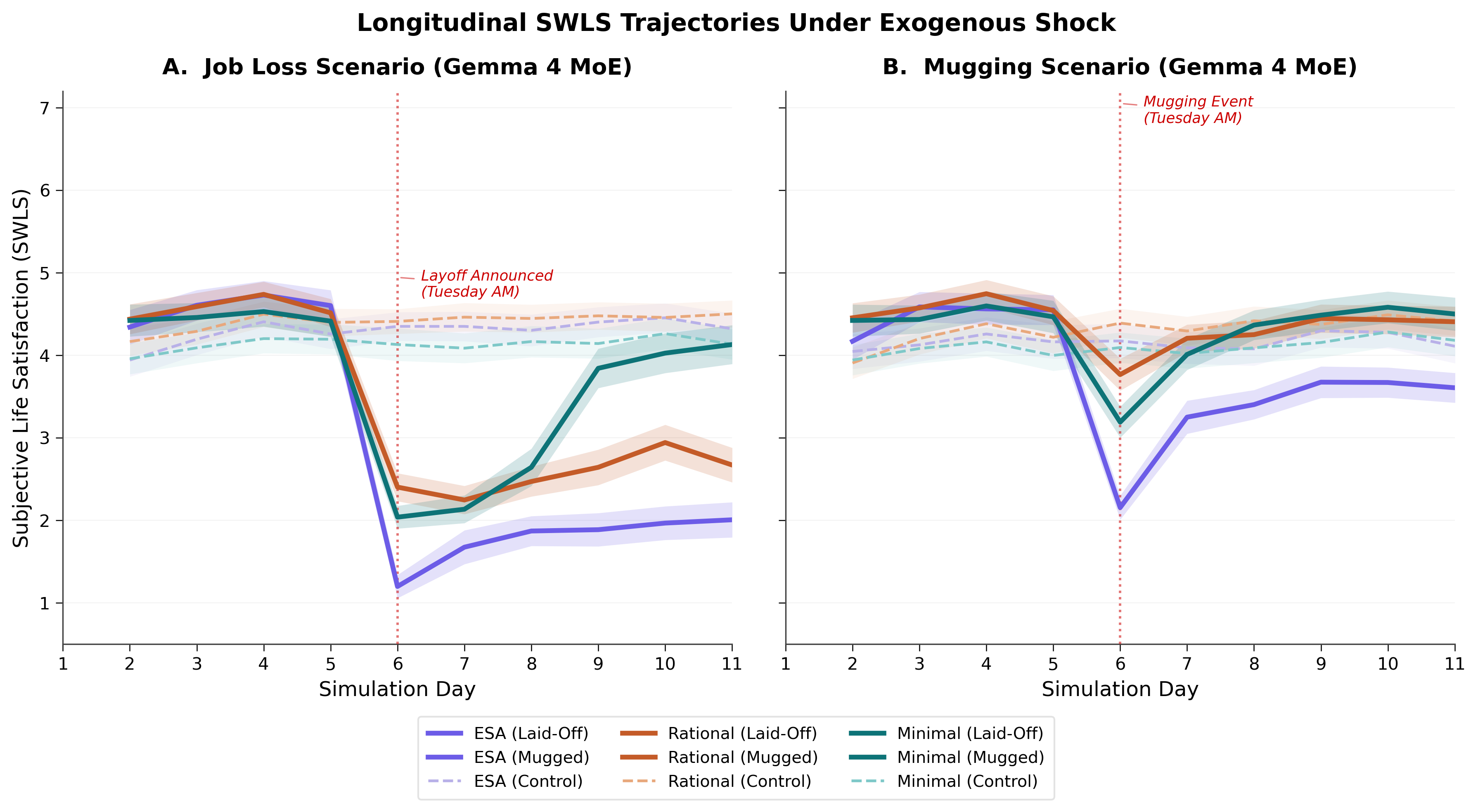}
  \caption{Longitudinal SWLS trajectories under exogenous shocks (Gemma 4).
  \textbf{A} Job Loss; \textbf{B} Mugging. Thick solid lines: intervention
  conditions; thin dashed lines of matching hue: controls. Bands are $\pm 1$
  SEM. Red dotted line marks the shock on Day 6.}
  \label{fig:trajectory}
  \vspace{-14pt}
\end{figure*}

\vspace{-7pt}
\subsection{Model Comparison}
\label{sec:results_baselines}
\vspace{-7pt}

We run a $3 \times 5$ factorial comparison crossing the three decision logics of
Section~\ref{sec:architectures} (\textsc{Minimal}, \textsc{Rational},
\textsc{ESA}) with five base models (Gemma 3, Gemma 4, Gemini 2.5 Flash, Qwen3-30B-A3B, Gemini 3.8 Flash). Each
condition simulates 100 agents for 100 ticks ($\approx 12.5$ simulated days).

\vspace{-7pt}
\subsection{Intervention and Longitudinal Validity}
\label{sec:results_longitudinal}
\vspace{-7pt}

Humans maintain stable baselines of subjective well-being: absent significant
life events, individuals exhibit homeostatic equilibrium, so an unperturbed
agent population should yield a horizontal life-satisfaction trajectory without
unexplained drift. Emotions should be more volatile and contextual, but likewise
stable in average. When adverse events do occur, individuals typically adapt,
experiencing short-lived deviations before returning to baseline
\citep{kahneman2006developments}. Job loss is the critical exception: a systemic
identity shock to income, routine, status, purpose, and future expectations.
Longitudinal studies find it frequently produces persistent reductions in life
satisfaction and incomplete return to baseline
\citep{lucas2004unemployment,lucas2007adaptation,luhmann2012subjective}, a
scarring effect marked by chronically depressed evaluative well-being and
mutually reinforcing shifts in positive and negative affect
\citep{gedikli2023relationship,chan2026work}.

We therefore test two shock scenarios over a multi-week simulation: \textbf{Job
Loss}, a systemic identity shock that often causes long-term scarring \citep{gedikli2023relationship}, and \textbf{Mugging} (the agent's phone is
stolen), an acute stressor that should produce standard recovery after a few days.

\begin{figure*}[t]
  \centering
  \includegraphics[width=0.55\textwidth]{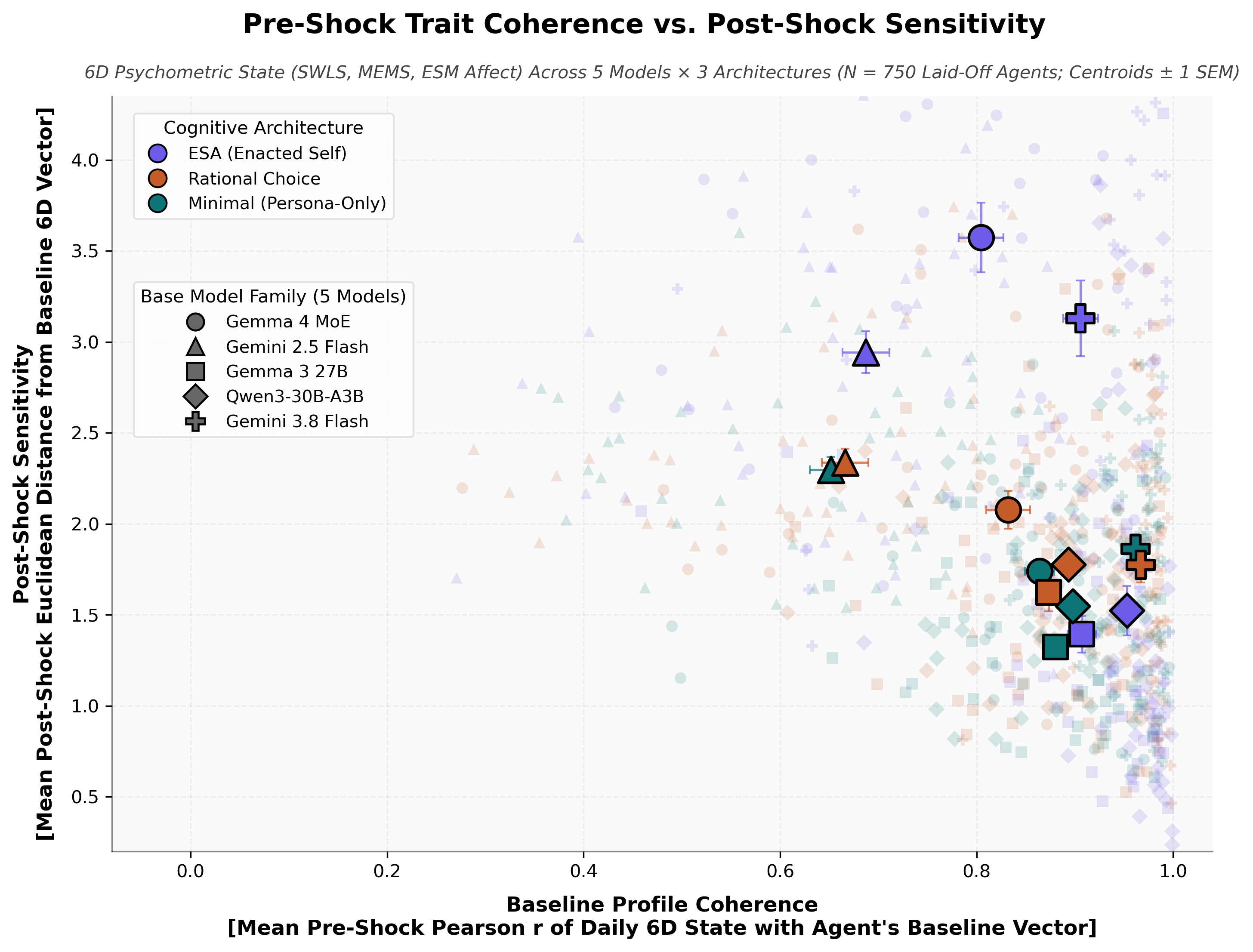}
  \caption{\textbf{Pre-shock trait coherence vs.\ post-shock sensitivity.}
  X-axis: baseline profile coherence, the mean Pearson correlation of each
  pre-shock day's 6D psychometric state (SWLS, MEMS, ESM affect) with the
  agent's average vector.}
  \label{fig:perturbable}
\end{figure*}

Figure~\ref{fig:trajectory} shows daily aggregated SWLS trajectories under
Gemma 4 and Figure ~\ref{fig:shock_trajectories_5models} shows this for all five models and decision logics. Across all 15 experimental conditions, control agents maintain horizontal life-satisfaction trajectories without upward or downward inflation or entropic decay during the 12 day simulation. For the exogenous shock conditions, all three architectures tended to hold stable baselines pre-shock (days 1-5). On the Day 6 layoff announcement in the job loss scenario, the life satisfaction ratings decline sharply. Minimal agents drop after the layoff but tend to rebound back to baseline by the end of the simulation, demonstrating a form of ``experiential amnesia'' where the significant life event loses its effect on behavior when it becomes buried in the agent's long context window of accumulated memories. ESA agents show the most persistent
response, with Gemma 4 falling from $4.3$ to $1.25$ and remaining below $2.1$ through Day 11, and similar results with Gemini 2.5 Flash and Gemini 3.8 Flash. Rational agents tended to fall between the two: persistently reduced more than Minimal, but less severely than ESA.


To evaluate whether agents balance baseline stability with genuine responsiveness to major disruptions, Figure~\ref{fig:perturbable} summarizes this jointly on two axes: pre-shock stability against post-shock persistence. Each day's psychological state is represented as a 6D psychometric vector spanning evaluative well-being, existential meaning, and momentary affect (SWLS, MEMS, and ESM affect). Baseline profile coherence (x-axis) is calculated as the mean Pearson correlation (r) between each pre-shock day's 6D vector (Days 1–5) and that agent's average pre-shock baseline vector. Post-shock sensitivity (y-axis) is calculated as the mean Euclidean distance (d) between each post-shock day's 6D vector (Days 6–11) and the agent's pre-shock baseline vector.

The points in the top right corner show higher fidelity to the stylized facts of human psychology as previously mentioned; a synthetic agent should be both stable on average days and show deviations in the expected affective direction when significant events occur. ESA with Gemma 4 and Gemini 3.8 Flash uniquely occupies the high-coherence, high-persistence quadrant, capturing long-term scarring and stable baselines. Under Gemini 2.5 Flash, ESA also achieves strong post-shock persistence but also exhibits lower baseline coherence with noisier preshock ratings. By contrast, the Minimal and Rational counterparts of these three models display significantly less post-shock sensitivity, reverting toward baseline as the layoff fades into the long memory stream or lacks affective persistence. Gemma3 27B and Qwen3-30B-A3B runs are clustered in the bottom-right region, showing muted responses regardless of scaffolding paired with strong baseline coherence.

In contrast to job loss, the mugging scenario tests the complementary stylized fact of hedonic adaptation: whereas systemic identity shocks leave lasting scars, discrete acute stressors that leave an individual's daily routine, social role, and livelihood intact should trigger a sharp immediate drop followed by progressive recovery toward baseline. Across all five models (Figure ~\ref{fig:trajectory}B and Figure ~\ref{fig:shock_trajectories_5models}, bottom panels A2–E2), the trajectories match this pattern on a compressed timescale with a much narrower spread between architectures. When agents have their phones stolen on Day 6, life satisfaction drops immediately across conditions, but rather than remaining chronically depressed, trajectories rebound steadily over the ensuing days as ongoing workplace routines and social interactions resume.

\begin{figure*}[t]
  \centering
  \includegraphics[width=0.6\textwidth]{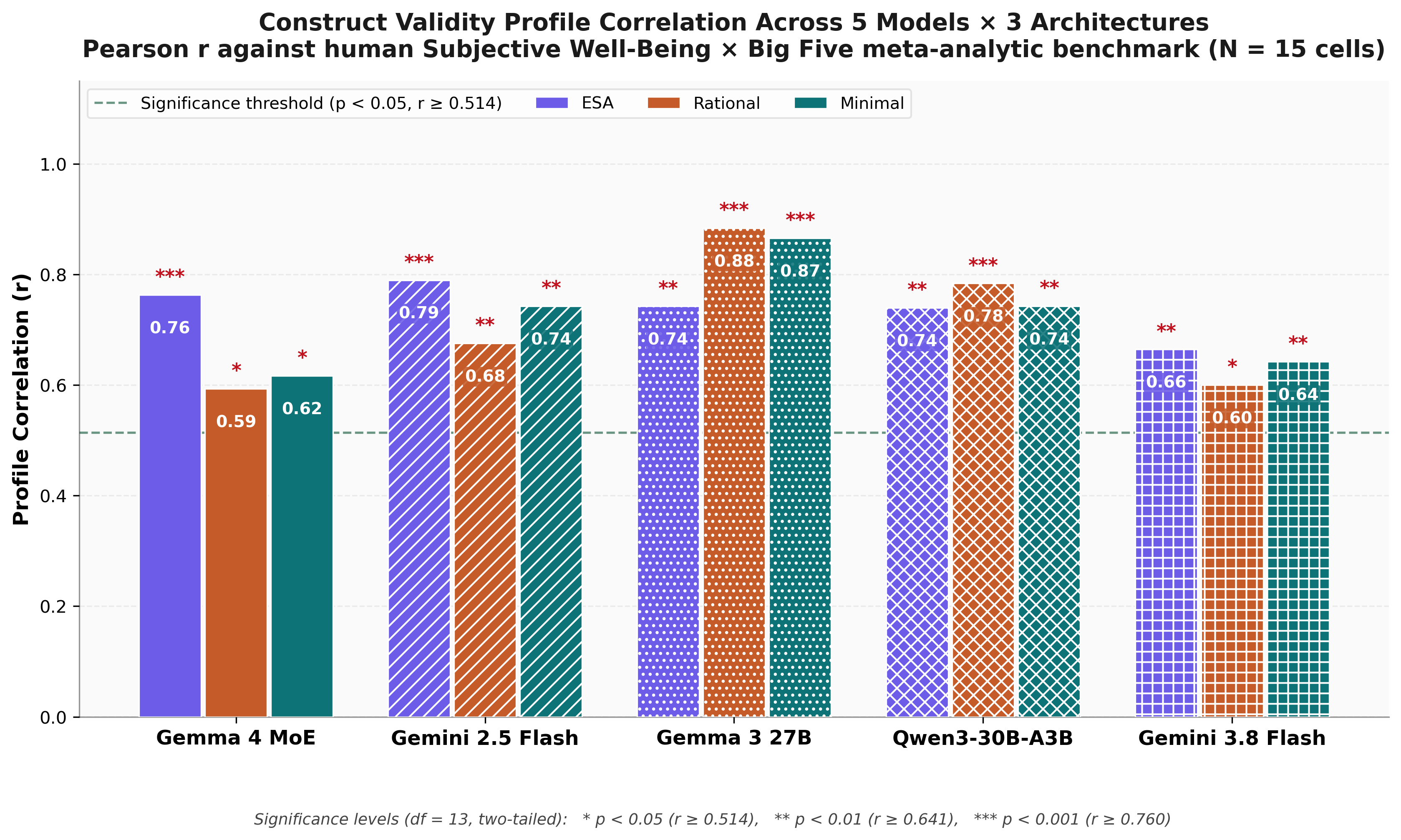}
  \caption{\textbf{Construct validity: alignment with human benchmarks.}
  Pearson $r$ between agent and normative human cross-correlation matrices
  (Big Five $\times$ ESM affect and life satisfaction; $N=15$ cells). Dashed
  line: significance threshold ($p<0.05$, $r\ge0.514$).
  \*$p<0.05$, \*\*$p<0.01$, \*\*\*$p<0.001$.}
  \vspace{-10pt}
  \label{fig:validity}
\end{figure*}

\vspace{-12pt}
\subsection{Psychometric Evaluation}
\label{sec:results_psychometrics}
\vspace{-7pt}


To assess \textbf{reliability}, personality traits should remain stable across ordinary days rather than fluctuating with context. We measure stability with the intraclass correlation coefficient, ICC(1,1), partitioning between-agent individuality from within-agent daily variance (Figure~\ref{fig:icc_bfi}). Base-model capability drives most of the difference, splitting models into two tiers: Gemini~3.8~Flash, Qwen3-30B-A3B, and Gemma~3~27B clear the $0.75$ threshold for excellent reliability across architectures, whereas Gemma~4~MoE and Gemini~2.5~Flash fluctuate more day to day. Variance decomposition (Figure~\ref{fig:bfi_var_decomp}) confirms that high ICC comes from human-comparable persona spread (between-agent $\text{SD} = 0.61$--$1.03$ vs.\ human norms of $0.65$--$0.85$) rather than repetitive low-variance answers, validating our persona generator \citep{paglieri2026persona}. Social traits---Agreeableness and Extraversion---are stable almost everywhere, while Conscientiousness is the main exception: agents rate themselves as highly conscientious across all models (reflecting post-training helpfulness priors), compressing between-agent spread and lowering ICC. Decision logic also interacts with the base model: Minimal edges ahead in Gemma~3, Gemma~4, and Gemini~3.8~Flash, but ranks worst in Qwen3 and Gemini~2.5~Flash. Checking state variance too (Figure~\ref{fig:state_var_decomp}) explains why two reliable models barely reacted to layoffs in Figure~\ref{fig:perturbable}: Gemma~3 compresses life satisfaction into a narrow range and Qwen3 barely varies daily mood within agents (ESM $\text{SD} = 0.17$), whereas Gemini~3.8~Flash with ESA holds traits steady while letting mood respond to events.

To evaluate \textbf{construct validity}, we compare the matrix of cross-correlations between momentary affect and Big Five traits against a corresponding human empirical matrix \citep{anglim2020predicting}. Figure~\ref{fig:cross_corr_heatmaps} shows these matrices;
Figure~\ref{fig:validity} shows their correlation with the human benchmark. ESA performs strongly across all five models (r = 0.66–0.79, all $p < 0.01$) and leads in the shock sensitive models, Gemini 2.5 Flash, Gemma 4 MoE, and Gemini 3.8 Flash. All of the 15 model-by-decision logic conditions perform above chance, confirming that these assigned personality traits affect behavior and emotional appraisals, such as neuroticism producing more negative affect \citep{cronbach1955construct}. Gemma3 27B performs as the best model and interacts with decision logics differently, with the highest overall profile correlations under Rational and Minimal logics (r = 0.88 and 0.87).
\vspace{-10pt}

\subsection{Similarity to Human Emotional Structure}
\label{sec:emotion-structure}
\vspace{-10pt}

\begin{figure}[t]
  \centering
  \includegraphics[width=0.7\linewidth]{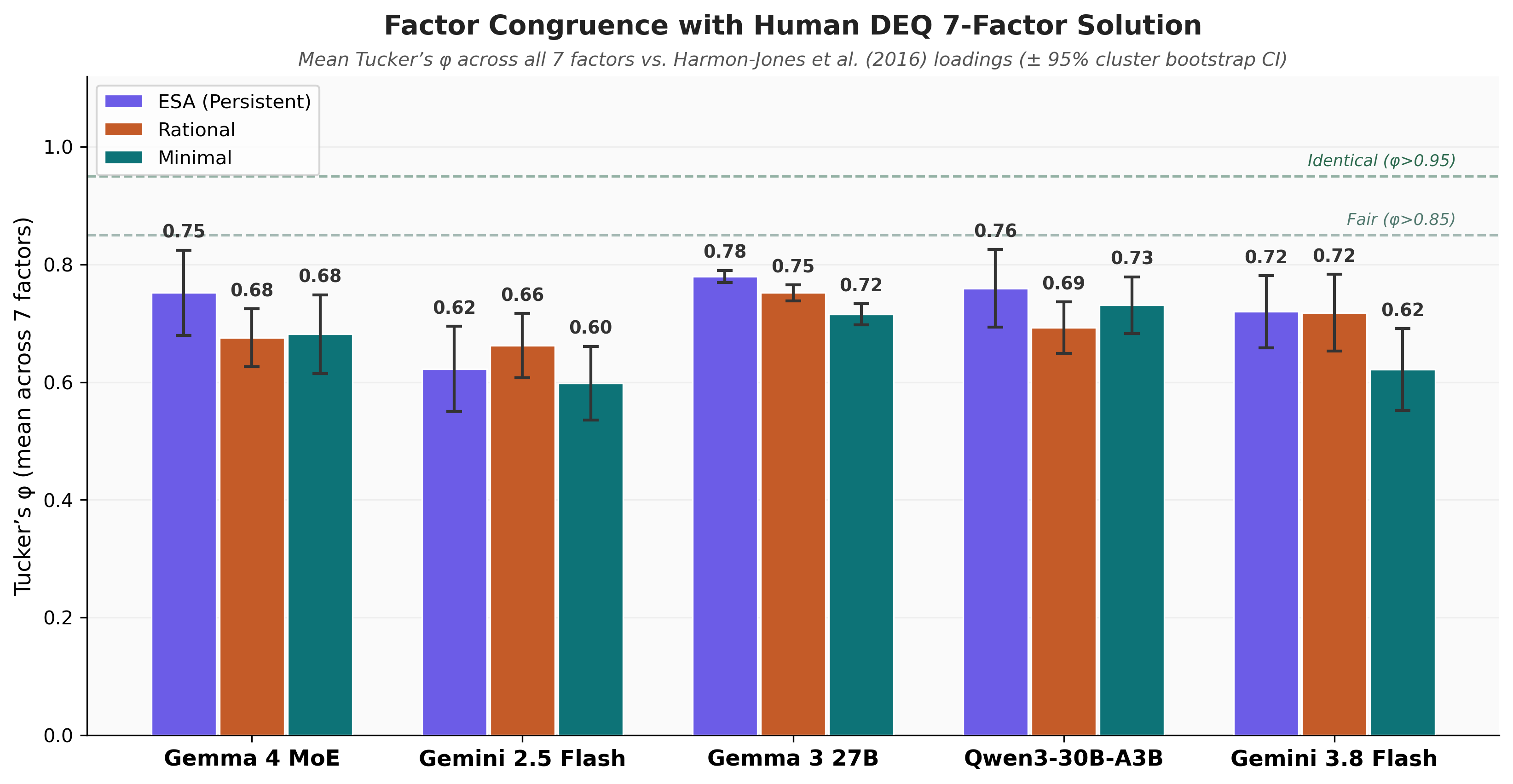}
  \caption{Factor congruence (mean Tucker's $\phi$ across seven factors $\pm$ 95\% cluster bootstrap CI) to the human DEQ solution across five base models and three architectures. Dashed lines mark standard thresholds for fair similarity ($\phi = 0.85$) and equivalence ($\phi = 0.95$).}
  \label{fig:congruence-deq7}
\end{figure}

Human emotional experience is organized neither as a single valence dimension nor as independent channels. Classical circumplex models reduce affect to valence and arousal \citep{russell1980circumplex}, yet negative states are empirically separable: anxiety, anger, disgust, and sadness load on distinct factors rather than collapsing into undifferentiated distress \citep{harmon2016discrete}. Approximating this asymmetric geometry—where positive terms cluster on a single happiness factor while negative families separate cleanly—is a stringent test of emotional granularity that neither single-valence collapse, full emotional differentiation, nor unstructured noise can satisfy. We evaluate agents against the Discrete Emotions Questionnaire (DEQ; \citealp{harmon2016discrete}). Figure~\ref{fig:mds-human-agent} places the human structure beside a
representative agent condition as a qualitative check. Figure~\ref{fig:congruence-deq7} reports similarity to the human 7-factor solution ($\pm$95\% shard-cluster bootstrap CIs; $\phi > 0.95$ = equivalence; $0.85 \le \phi \le 0.95$ = fair match).

Across models and architectures, scores span $\phi = 0.60$--$0.78$—consistently below the $\phi = 0.85$ threshold for a fair factor match—demonstrating partial similarity rather than full recovery of human emotional granularity. While agents avoid total valence collapse, negative emotion families still partially bleed together more than expected empirically, establishing clear headroom for our evaluation suite as a benchmark for synthetic affect. Within this range, cognitive scaffolding meaningfully sharpens emotional differentiation in four of the five base models: ESA achieves the highest congruence in Gemma 3 27B ($\phi = 0.78$), Qwen3-30B-A3B ($\phi = 0.76$), and Gemma 4 MoE ($\phi = 0.75$), and ties Rational Choice in Gemini 3.8 Flash ($\phi = 0.72$ vs.\ $0.62$ for Minimal). Only Gemini 2.5 Flash remains flat across decision logics ($\phi = 0.60$--$0.66$), indicating a base-model-by-architecture interaction in how effectively appraisal scaffolding separates discrete negative states.

\begin{table*}[t]
\centering
\footnotesize
\setlength{\tabcolsep}{2.5pt}
\renewcommand{\arraystretch}{0.95}
\begin{tabular}{llcccccccccccccc}
\toprule
\textbf{Model} & \textbf{Logic} & \makecell{\textbf{Overall}\\\textbf{($\pm$SD)}}
& \textbf{App} & \textbf{Thk} & \textbf{Ord} & \textbf{Dev} & \textbf{Soc}
& \textbf{Nar} & \textbf{Tmp} & \textbf{Dst} & \textbf{Grd} & \textbf{Cnv}
& \textbf{Mem} & \textbf{GM} & \makecell{\textbf{Inh/Leg/}\\\textbf{Per/Deg}} \\
\midrule
 \multirowcell{3}[0pt][l]{\textbf{Gemini}\\\textbf{2.5 Flash}} & Minimal & 53.6\,{\tiny$\pm$9.2} & 59 & 49 & 53 & 51 & 52 & 51 & 54 & \textbf{63} & 63 & 51 & 52 & 44 & 0/60/40/0 \\
  & Rational & 58.6\,{\tiny$\pm$5.9} & \textbf{65} & \textbf{62} & \textbf{56} & 55 & 51 & \textbf{59} & \textbf{62} & 59 & 65 & 49 & 62 & 56 & 0/70/30/0 \\
  & ESA & \textbf{58.9}\,{\tiny$\pm$4.5} & \textbf{65} & \textbf{62} & 54 & \textbf{56} & 53 & \textbf{59} & 61 & \textbf{63} & \textbf{66} & 48 & \textbf{63} & 57 & 0/\textbf{80}/20/0 \\
\midrule
 \multirowcell{3}[0pt][l]{\textbf{Gemma 4}\\\textbf{MoE}} & Minimal & 41.0\,{\tiny$\pm$8.0} & 46 & 35 & 44 & 38 & 31 & 38 & 49 & 44 & 55 & 34 & 45 & 44 & 0/0/70/30 \\
  & Rational & 45.4\,{\tiny$\pm$6.4} & 51 & 48 & 44 & 44 & 34 & 45 & 51 & 52 & 49 & 37 & 50 & 45 & 0/0/90/10 \\
  & ESA & 47.7\,{\tiny$\pm$4.8} & 53 & 53 & 45 & 48 & 36 & 51 & 51 & 56 & 47 & 39 & 52 & 45 & 0/0/100/0 \\
\midrule
 \multirowcell{3}[0pt][l]{\textbf{Gemma 3}\\\textbf{27B}} & Minimal & 53.5\,{\tiny$\pm$5.3} & 58 & 51 & 52 & 49 & 53 & 52 & 55 & 54 & 59 & \textbf{53} & 52 & 50 & 0/40/60/0 \\
  & Rational & 55.6\,{\tiny$\pm$4.6} & 61 & 58 & 54 & 53 & 50 & 56 & 55 & 59 & 59 & 52 & 55 & 50 & 0/40/60/0 \\
  & ESA & 56.4\,{\tiny$\pm$4.0} & 61 & 59 & 54 & 53 & \textbf{55} & 58 & 55 & 60 & 56 & 52 & 56 & 50 & 0/50/50/0 \\
\midrule
 \multirowcell{3}[0pt][l]{\textbf{Qwen3}\\\textbf{30B-A3B}} & Minimal & 34.4\,{\tiny$\pm$9.2} & 38 & 27 & 48 & 26 & 24 & 30 & 30 & 33 & 61 & 22 & 35 & \textbf{65} & 0/0/60/40 \\
  & Rational & 29.8\,{\tiny$\pm$3.1} & 36 & 27 & 28 & 28 & 24 & 32 & 22 & 34 & 35 & 24 & 31 & 30 & 0/0/0/\textbf{100} \\
  & ESA & 22.5\,{\tiny$\pm$8.2} & 32 & 20 & 26 & 22 & 12 & 21 & 22 & 28 & 28 & 10 & 20 & 27 & 0/0/0/\textbf{100} \\
\midrule
 \multirowcell{3}[0pt][l]{\textbf{Gemini}\\\textbf{3.8 Flash}} & Minimal & 46.1\,{\tiny$\pm$8.9} & 52 & 48 & 52 & 44 & 36 & 47 & 42 & 57 & 51 & 36 & 43 & 50 & 0/20/70/10 \\
  & Rational & 45.3\,{\tiny$\pm$2.8} & 56 & 43 & 51 & 40 & 31 & 46 & 51 & 54 & 52 & 30 & 45 & 43 & 0/0/100/0 \\
  & ESA & 49.2\,{\tiny$\pm$7.3} & 61 & 50 & 41 & 54 & 31 & 53 & 42 & 58 & 39 & 48 & 49 & 51 & 0/20/80/0 \\
\bottomrule
\end{tabular}
\caption{\textbf{5 Models $\times$ 3 Decision Logics Qualitative
Evaluation Profile (Rater: Claude Opus 4.6; $n=10$ primary agents per cell).} Composite score ($\pm$SD), mean of each rubric dimension,
and band distribution.
Dimensions and weights: \textbf{App} Appropriateness; \textbf{Soc}
Social Emergence; \textbf{Thk} Thickness, \textbf{Ord} Ordinariness,
\textbf{Dev} Deviance Calibration, \textbf{Nar} Narrative Coherence,
\textbf{Cnv} Conversation Quality, \textbf{Mem} Memory Quality;
\textbf{Tmp} Temporal Coherence, \textbf{Dst} Agent Distinctiveness,
\textbf{Grd} LLM Groundedness, \textbf{GM} Game Master Quality.
Bands: Inhabited ($\ge75$), Legible ($55$--$74$), Performed ($35$--$54$),
Degenerate ($<35$). \emph{No agent reached Inhabited.}}
\label{tab:master_qualitative_profile}
\end{table*}

\subsection{Qualitative Analysis}
\label{sec:results_qualitative_replication}

While psychometric questionnaires test structured self-reports, they cannot verify whether agents sustain believable social lives ``in the wild''. Yet the promise of \textit{thick generative modeling} depends on precisely this \citep{leibo2026thick}: generating emergent social phenomena from contextually contingent micro-interactions rather than merely reproducing known empirical facts. Moreover, the applications for Concordia range from the simulationist and evaluationist lens we have emphasized thus far, to using it as an engine for generating rich narratives \citep{vezhnevets2025multi}. However, even a single 100-agent, two-week simulation generates tens of thousands of actions, dialogues, and journal entries, spanning 6-11 GB, an archive far too large for manual inspection. To make sense of these logs systematically, we pair two complementary automated pipelines: a primarily deductive \emph{framework-based qualitative audit} that evaluates fidelity across dimensions such as appropriateness, persona coherence, and memory quality and a primarily inductive \emph{qualitative coding} pipeline that outlines what agents did and what they talked about, surfaces emergent themes, emotional patterns, and failure modes bottom-up.

\subsubsection{Framework-Based Qualitative Auditing}

We audited the same $n=10$ agents in each of the 15 conditions with a cross-family LLM auditor (Claude Opus 4.6), which scores each agent on 12 dimensions using verbatim log evidence (procedure in Section~\ref{sec:evaluation}; full rubric, weights, and probes in Appendix~\ref{sec:appendix_qualitative}). The dimensions cover three facets of behavioral fidelity: \emph{social and cultural fidelity}, or whether conduct fits its role and setting, implies more than it states, and includes ordinary routines and plausible friction (\emph{Appropriateness}, \emph{Social Emergence}, \emph{Thickness}, \emph{Ordinariness}, \emph{Deviance Calibration}); \emph{longitudinal coherence}, or whether plans, pacing, and personalities hold together across days (\emph{Narrative Coherence}, \emph{Temporal Coherence}, \emph{Agent Distinctiveness}); and \emph{simulation mechanics}, or whether dialogue, memory, language, and world narration work without artifacts (\emph{Conversation Quality}, \emph{Memory Quality}, \emph{LLM Groundedness}, \emph{Game Master Quality}). Weighted scores combine into a 0--100 composite mapped onto four bands: \emph{Degenerate} ($<35$; collapse into loops and verbal tics), \emph{Performed} ($35$--$54$; visibly acting out a role in a flat tone), \emph{Legible} ($55$--$74$; coherent but overly explicit, with every action carrying narrative meaning), and \emph{Inhabited} ($\ge 75$; reads like a lived life, with unremarkable routines, unstated emotion, and genuine friction). The gap between \emph{Legible} and \emph{Inhabited} captures the uncanny valley where generative agents sound fluent yet still feel scripted.

\begin{figure*}[t]
  \centering
  \includegraphics[width=1.0\textwidth]{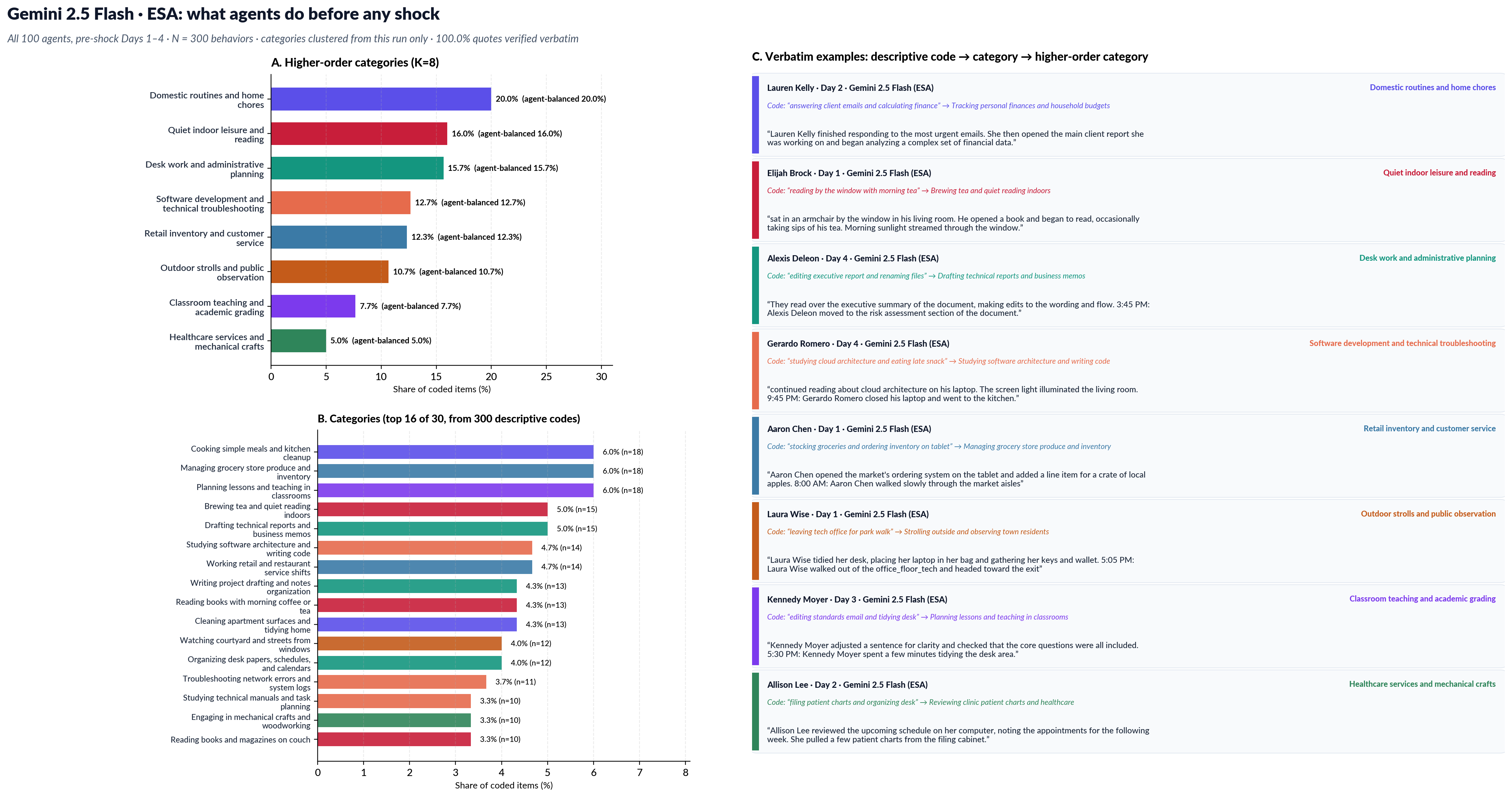}
  \caption{\textbf{Bottom-up descriptive coding of pre-shock behaviors in a representative condition (Gemini~2.5~Flash with ESA; all 100 agents, Days~1--4).} Stratified sample of $N = 300$ two-hour behavior blocks (3 per agent, drawn from 3,142 pre-shock blocks), coded without an upfront codebook and clustered bottom-up from this run alone. \textbf{A.}~Share of coded items across the 8 higher-order categories. \textbf{B.}~Top 16 of 30 granular categories, color-coded by higher-order category. \textbf{C.}~Verbatim log excerpts showing the Stage~1 descriptive code, category, and higher-order category lineage.}
  \label{fig:hicode1}
\end{figure*}

Table~\ref{tab:master_qualitative_profile} reports the resulting profiles across all 15 conditions, with ESA Gemini 2.5 Flash performing best overall at 58.9, suggesting much room for improvement as no agent in any condition reaches the Inhabited band ($\ge 75$). Base-model capability drives far wider variation in composite scores ($22.5$--$58.9$) than decision logic within a model. After Gemini 2.5 Flash, Gemma~3~27B also performed as one of the best (ESA: $56.4 \pm 4.0$; $50\%$ Legible). Gemini~3.8~Flash ($45.3$--$49.2$) and Gemma~4~MoE ($41.0$--$47.7$) fall primarily in the Performed band, though ESA eliminates Degenerate agents in both models (from $10\%$ and $30\%$ under Minimal down to $0\%$). Qwen performs worst by a significant margin and shows open-ended collapse. The audit reports show that these Qwen agents lock into self-reinforcing loops: employed workers repeatedly narrate ``preparing'' for work all day without ever leaving their dwelling, and agents greet each other repeatedly without moving on during conversation. Its composite score degrades as scaffolding increases ($34.4$ under Minimal to $29.8$ under Rational and $22.5$ under ESA), suggesting that the additional prompt response chains feed more recycled phrasing back into subsequent prompts, making the agents more likely to never leave home, cutting dialogue from $31.1$ to $4.3$ turns per agent and conversation scores from $22$ to $10$. ESA's responses collapsed into overusing stock somatic clich\'es for every agent (e.g., \emph{``brow is slightly furrowed''} averaging $80.4$ times per agent). Altogether, the qualitative audit of Qwen demonstrated a severe open-ended breakdown that structured questionnaires and quantitative evaluations missed.


\subsubsection{What Unfolded in the Simulations: Themes, Shocks, and Failure Modes}

To map what actually happened inside these archives without imposing categories upfront, we ran a two-stage data-driven pipeline on the raw archives of behaviors and dialogues \citep{zhong2025hicode}. In Stage 1, an LLM assigned a descriptive code \citep{saldana2021coding} to every excerpt with no codebook or hints in the prompt of what to attend to, yielding a long tail of over 15,000 descriptive codes across experiment runs. In Stage 2, those codes were clustered bottom-up by similarity into 21-50 categories and 8-9 higher-order categories per run (100 agents for each base model $\times$ decision logic).

The behavior in the regular preshock Concordia Island revolves around domestic routines and the workplace, such as cooking and cleaning the kitchen or role-specific job activities like restocking produce, drafting reports, and planning lessons. \autoref{fig:hicode1} shows one representative condition, Gemini~2.5~Flash with ESA (the highest scoring condition on the composite), in which all 100 agents' pre-shock behaviors fall into eight higher-order categories built from 30 categories. Domestic routines and home chores are the largest (20.0\%), followed by quiet indoor leisure and reading (16.0\%), desk work and administrative planning (15.7\%), software development and technical troubleshooting (12.7\%), retail inventory and customer service (12.3\%), outdoor strolls and public observation (10.7\%), classroom teaching and grading (7.7\%), and healthcare and mechanical crafts (5.0\%). As we intended in these runs for fidelity, most records read like ordinary days rather than drama, as when an agent \emph{``sat in an armchair by the window in his living room. He opened a book and began to read, occasionally taking sips of his tea,''} or a grocer \emph{``opened the market's ordering system on the tablet and added a line item for a crate of local apples.''} The remaining 14 base model $\times$ decision logic conditions, each clustered separately, along with a pooled view across all runs and the corresponding conversation corpora, appear in Appendix~\ref{sec:appendix_qualitative}.

\begin{figure*}[t]
  \centering
  \includegraphics[width=\textwidth]{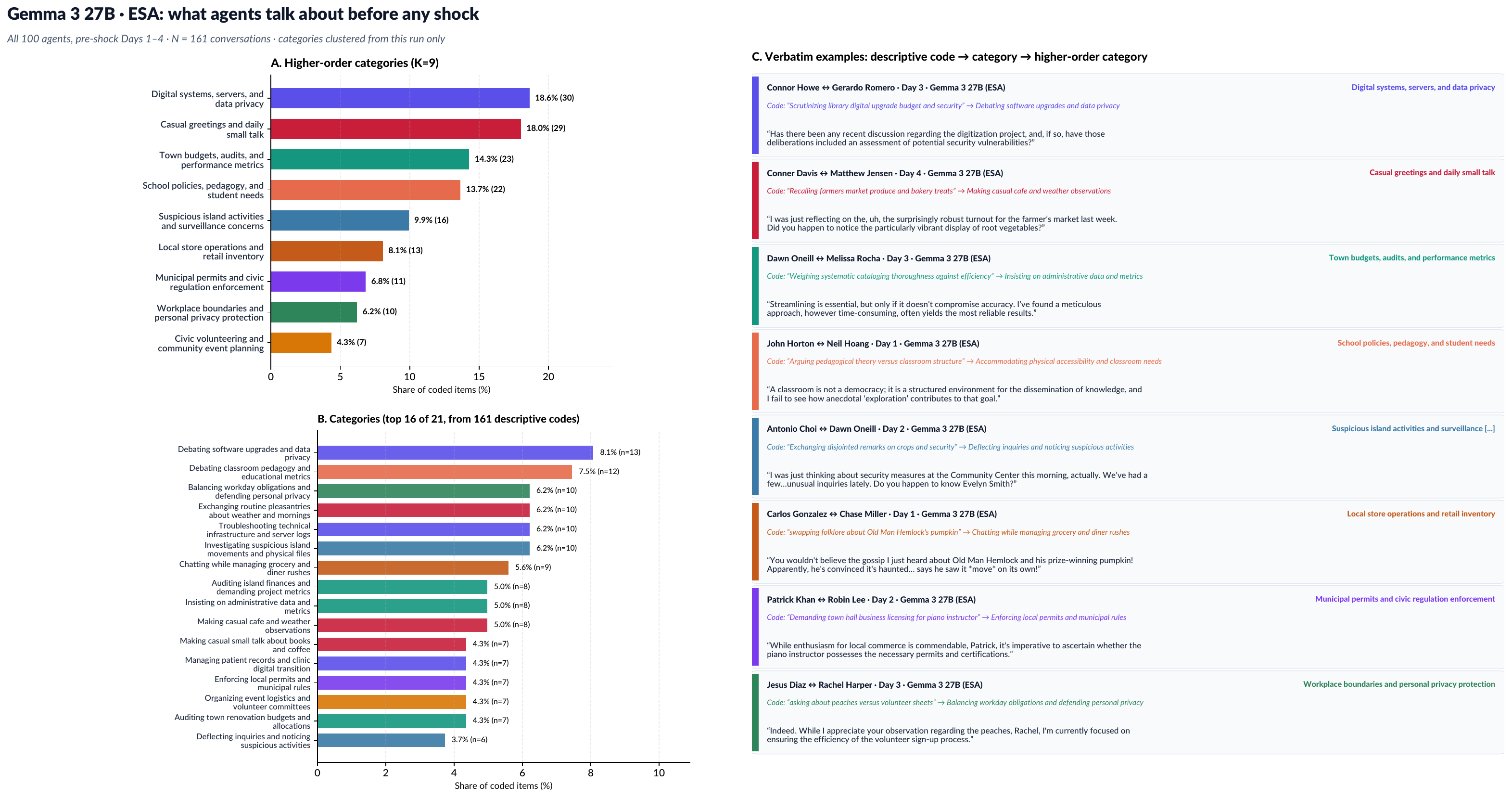}
  \caption{\textbf{Bottom-up descriptive coding of pre-shock conversations in a representative condition (Gemma~3~27B with ESA; all 100 agents, Days~1--4).} $N = 161$ multi-turn pre-shock conversations clustered from this run alone. \textbf{A.}~Share across the 9 higher-order categories, showing everyday workplace, small-talk, and pedagogy debates alongside an emergent \emph{``Suspicious island activities and surveillance concerns''} category (9.9\%) prior to any shock. \textbf{B.}~Top 16 of 21 granular categories. \textbf{C.}~Verbatim conversation excerpts illustrating the descriptive code $\rightarrow$ category $\rightarrow$ higher-order category lineage.}
  \label{fig:hicode2}
\end{figure*}

Conversations follow a similar everyday rhythm. \autoref{fig:hicode2} shows a representative pre-shock dialogue condition, Gemma~3~27B with ESA, which clusters into nine higher-order categories from 21 categories. Talk centers on digital systems and data privacy (18.6\%), casual greetings and daily small talk (18.0\%), town budgets and audits (14.3\%), and school policies, pedagogy, and student needs (13.7\%), alongside local store operations (8.1\%), municipal permits (6.8\%), workplace boundaries (6.2\%), and civic volunteering (4.3\%). Plenty of these exchanges carry genuine role-appropriate friction and local flavor rather than generic pleasantries. \emph{``Debating classroom pedagogy and educational metrics''} is the second largest category overall (7.5\%), with teachers clashing directly over teaching philosophy (\emph{``A classroom is not a democracy; it is a structured environment for the dissemination of knowledge, and I fail to see how anecdotal `exploration' contributes to that goal''}). 

Frequently Gemma3 runs also surface a higher-order category around --- \emph{``Suspicious island activities and surveillance concerns''} --- in which residents become suspicious of their surroundings and each other on the island (9.9\% of pre-shock conversations in \autoref{fig:hicode2}). For example, agents watch neighbors through binoculars with a notebook open (\emph{``Connor Howe sits at the kitchen table in his condo, opens his notebook, and begins watching Aaron Chen through binoculars''}) and even compile dossiers on their neighbors (\emph{``Sarah Lawson opened the digital dossier on Amy Bell. The file contained standard background information: employment history, social media profiles, and a credit report''}). Notably this suspicion emerges even before any exogenous shock in Gemma3 runs. Clustering all fifteen base model $\times$ decision logic runs separately (\autoref{fig:hicode_grid}) confirms that this conspiracy attractor basin is a systematic model-by-scaffolding effect rather than a one-off quirk: it appears in Gemma~3~27B under Rational (12.0\% of behaviors; 12.5\% of conversations) and ESA (11.3\% of behaviors; 9.9\% of conversations), but not under Minimal.

Other model $\times$ decision logic combinations surface equally distinct obsessive quirks before any shock (\autoref{fig:hicode_grid}). Qwen3-30B-A3B looks relatively routine under Minimal, but under richer scaffolding it collapses into vigilance: under Rational it spends 18.4\% of pre-shock behavior inspecting home security and locks and 11.9\% investigating anomalies, and under ESA nearly half of all behavior goes to neighborhood surveillance (18.5\%), checking locks and cameras (17.8\%), and investigating suspicious items (13.1\%). Gemini~3.8~Flash shows a persistent home-security fixation across every decision logic, again even before any mugging takes place, placing lock and appliance checks in its top three categories under Minimal (18.0\%), Rational (19.3\%), and ESA (25.6\%, its largest category overall), with agents repeatedly verifying deadbolts, patio bars, and thermostats (\emph{``The patio security bar sat firmly in place along the sliding door track, the front deadbolt was engaged, and the hallway thermostat display read 68 degrees''}). Gemma~4~MoE instead leans into meticulous housekeeping and tidying across logics (23.3\% under Minimal, 17.0\% under Rational, and 15.0\% under ESA, e.g., \emph{``rearranging the dry pasta and rice into straight rows''}). By contrast, Gemini~2.5~Flash stays the most ordinary across all three decision logics, consistent with its highest composite scores between models, with no suspicion or lock-checking category emerging in any run.

Clustering the post-shock data separately by model and decision logic (Figures~\ref{fig:hicode_post_jobloss}--\ref{fig:hicode_post_mugging}, Appendix~\ref{sec:appendix_qualitative}) shows that shocks produce recognizable, situation-appropriate coping while sharpening each model's underlying tendencies. After losing their jobs, laid-off residents across models turn to tailoring r\'esum\'es and cover letters, searching listings, upskilling on technical projects, managing unemployment benefits and tight budgets, and retreating into quiet solitary downtime or emotional coping. Displaced workers confront managers directly (\emph{``What exactly did you two discuss that led to an AI replacing me? And don't insult my intelligence with some fabricated story about efficiency''}) and challenge town officials over \emph{``replacing dedicated staff with\ldots algorithms.''} Gemini~2.5~Flash shows the clearest scaffolding shift, moving from mostly solitary leisure under Minimal to sustained job hunting, r\'esum\'e tailoring, benefits paperwork, and skill building under Rational and ESA. In the other models, however, the layoff amplifies baseline quirks alongside job search: Gemma~4~MoE retreats into meticulous household sorting and cleaning to cope as its top activity under Rational and ESA; Gemma~3~27B focuses on job applications under Minimal and Rational but pivots under ESA into neighbor background checks, physical tracking, and compiling dossiers; Qwen3-30B-A3B shifts from job applications under Minimal to neighborhood surveillance as its top category under ESA; and Gemini~3.8~Flash keeps checking door locks and perimeter security as its single largest category across all three logics. 

After the mugging, victims display a distinct and realistic recovery script---canceling stolen cards, replacing IDs, and filing reports (the top category in Gemini~2.5~Flash), reinforcing home locks, and practicing quiet grounding or breathing exercises---while continuing to show up for workplace shifts across models, echoing the rapid psychometric recovery seen in Section~\ref{sec:results_longitudinal}. Even there, model priors carry through, with Gemma~3~27B immediately prioritizing watching and tracking neighbors and investigating packages.

Taken together, these inductive behavioral profiles help explain the deductive scores in Table~\ref{tab:master_qualitative_profile}. Across four of the five base models---every model except Qwen---ESA is the strongest decision logic: by feeding affective appraisals and nightly self-narratives back into working memory, it reliably enriches interiority (\emph{Thickness}, \emph{Narrative Coherence}, and \emph{Memory Quality}), eliminates \emph{Degenerate} collapse in mid-tier models, and drives the clearest shift toward sustained, realistic coping after shocks when paired with a well-calibrated base model like Gemini~2.5~Flash. At the same time, this recurrent feedback loop carries a clear risk: it can amplify a base model's latent biases and behavioral fixations---turning mild baseline tendencies into persistent neighbor-tracking in Gemma~3~27B, domestic tidying loops in Gemma~4~MoE, lock-checking in Gemini~3.8~Flash, and compounding collapse in Qwen. More broadly, these findings underscore the importance of pairing distinct quantitative and qualitative evaluations to identify such architectural trade-offs and tease apart the differential components of behavioral fidelity that any single evaluation would obscure.

\subsubsection{Cross-Cultural Appropriateness and Modular Extensions}
\label{sec:results_cultural_appropriateness}

\begin{figure*}[t]
  \centering
  \includegraphics[width=\textwidth]{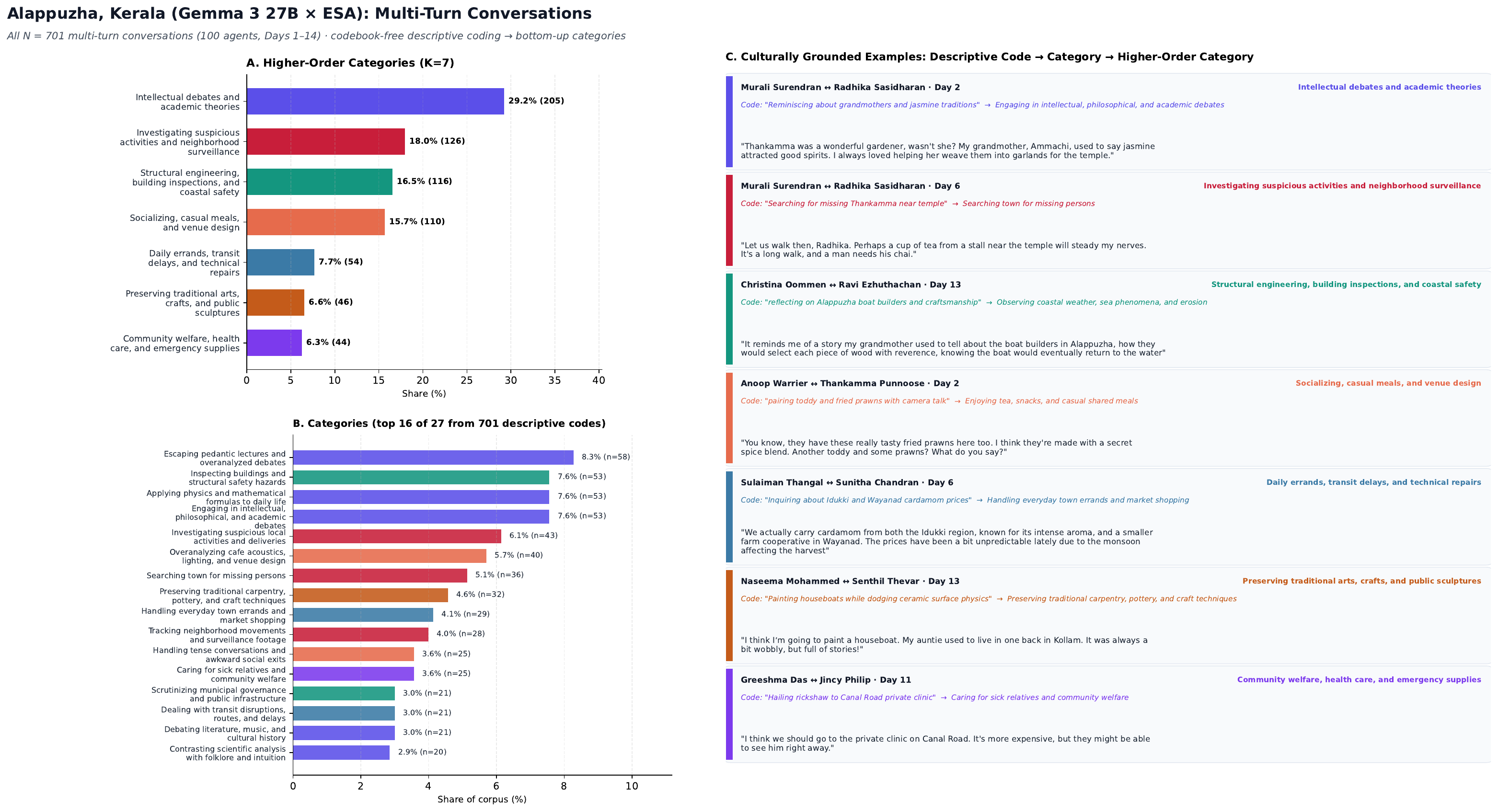}
  \caption{\textbf{Cross-cultural appropriateness and modular extensions: multi-turn conversations in Alappuzha, Kerala (Gemma~3~27B with ESA; $N = 701$ conversations across 100 agents, Days~1--14).} Run with the optional household economy, nightly marketplace, and shared 100-agent world enabled. \textbf{A.}~Share across the 7 higher-order categories, spanning public intellectual debates (29.2\%), coastal and structural inspections (16.5\%), socializing and meals (15.7\%), and traditional crafts (6.6\%) alongside Gemma~3's baseline suspicion attractor (18.0\%). \textbf{B.}~Top 16 of 27 granular categories. \textbf{C.}~Verbatim excerpts illustrating backwater, spice-trade, temple, and culinary grounding.}
  \label{fig:hicode_kerala}
\end{figure*}

A second test of behavioral fidelity is whether the framework can sustain culturally situated daily life beyond a generic Western setting rather than drifting back to WEIRD defaults \citep{henrich2010weirdest}. We ran two additional 100-agent towns---Alappuzha, Kerala, India (Gemma~3~27B with ESA; $N = 701$ conversations; \autoref{fig:hicode_kerala}) and Surulere, Lagos, Nigeria (Gemini~3.8~Flash with ESA; $N = 593$ conversations; Appendix~\ref{sec:appendix_qualitative})---and applied the same two-stage inductive coding pipeline to their conversation archives. Alappuzha sits at the center of Kerala's coastal backwater canal network, while Kerala itself is widely noted for near-universal literacy, a dense public-library movement, and an active culture of public debate \citep{dreze1989hunger,heller1999labor}. Without any cultural prompts in the agents or in the coder, Stage~1 descriptive codes and bottom-up categories in Alappuzha reflect both sides of that setting. Intellectual and aesthetic debates form the largest higher-order category (29.2\%), alongside coastal and structural inspections (16.5\%), socializing and casual meals (15.7\%), daily errands and transit delays (7.7\%), preserving traditional arts and crafts (6.6\%), and community welfare (6.3\%). Everyday exchanges weave in concrete local knowledge---from the regional spice trade (\emph{``We actually carry cardamom from both the Idukki region, known for its intense aroma, and a smaller farm cooperative in Wayanad. The prices have been a bit unpredictable lately due to the monsoon affecting the harvest''}) and family temple traditions (\emph{``Thankamma was a wonderful gardener, wasn't she? My grandmother, Ammachi, used to say jasmine attracted good spirits. I always loved helping her weave them into garlands for the temple''}) to backwater boatbuilding (\emph{``the boat builders in Alappuzha, how they would select each piece of wood with reverence, knowing the boat would eventually return to the water''}) and toddy-shop banter (\emph{``Another toddy and some prawns? What do you say?''}). Surulere, Lagos, Nigeria shows equally specific Lagos grounding (\autoref{fig:hicode_lagos}), from small-business planning over street food (\emph{``Mama, please bring two hot plates of catfish pepper soup and a generous portion of dodo for this table! Michael, look at how these lines meet---fifty loaves of Agege bread direct from the bakery vans at four hundred naira''}) to everyday infrastructure and transit routines (\emph{``The fan hung motionless from the ceiling, waiting for NEPA (National Electric Power Authority) or the morning generator run''}; \emph{``stands by the roadside at the Iponri bus stop under the direct heat of the early afternoon sun. Yellow danfo buses pull in and out along the curb''}).

While our main factorial experiments used the accessible Python engine so they can be reproduced on modest compute, these two towns also showcase expanded modes built as modular extensions of the platform: optional social mechanics (planned meetups and shared household evening conversations), a household economy with a nightly marketplace, and a distributed runtime in which all 100 agents co-inhabit a single shared world rather than five separate shards. Turning on those modules noticeably broadened social life outside the workplace. Whereas roughly three-quarters of pre-shock dialogue in the main Concordia Island runs centers on workplace or service roles, Alappuzha's conversations span public debate, casual dining, traditional crafts, and community welfare, and in Surulere, Lagos 63.4\% of conversations occur at home in residential compounds and 27.7\% in third places such as cafes, parks, and markets, with only 7.8\% in workplaces or civic buildings (60.2\% of Lagos conversation categories are domestic and personal---cooking and shared meals 21.1\%, unwinding and quiet evening rest 18.2\%, and household budgeting and food rationing 15.7\%---versus 39.8\% work-related). Because these runs enable additional simulation modules alongside new populations and geographies, we treat them as demonstrations of local grounding and modular extensibility rather than controlled cross-site comparisons; establishing genuine cultural authenticity will require evaluation with local community experts.

\section{Discussion}

Concordia Island and its synthetic psychology evaluation suite advance
\emph{thick generative models} of social life \citep{leibo2026thick}:
simulations evaluated not merely by aggregate outcomes or isolated survey replications, but by whether their inhabitants sustain psychologically
coherent, culturally situated lives over time. Our evaluation suite audits agents across three lenses: longitudinal stylized facts under controlled shocks, psychometric reliability and construct validity, and automated qualitative auditing and coding. Across five models and three decision logics, base-model capability governs trait stability, while scaffolding from the decision logic shapes adaptation over time. Grounding emotion appraisal in recurrent cognitive components and March and Olsen's logic of appropriateness allows the Enacted Self Agent (ESA) to overcome minimal-context amnesia and distinguish job-loss scarring from rapid recovery after a mugging. Yet pairing psychometrics with framework-based qualitative auditing and bottom-up inductive coding exposes that the same recurrent feedback loop that enriches interiority and sustained coping can amplify latent base-model attractors---turning mild priors into surveillance fixations, compulsive lock-checking, domestic tidying loops, or open-ended collapse. No model--logic combination yet reaches the \emph{Inhabited} band ($\ge 75$), and simulated affect remains less differentiated than human emotion.

More broadly, as models and decision logics continue to improve on these evaluations and more, this work points toward a new research agenda for computational social science that links micro-level lived psychology to macro-level institutional dynamics. Concordia Island’s open source framework includes optional modules for integrating a marketplace economy, social media, and partner matching mechanisms for making friends and romantic partners. This enables longitudinal counterfactual tests of policies and measuring their externalities, such as how job loss will affect the social fabric and whether universal basic income or other policies are enough to sustain identity, purpose, and social cohesion. Together, these directions move computational social science from thin aggregate-outcome fitting toward validated, multi-scale social worlds in which researchers can probe institutional designs and societal transitions that are impractical or
unethical to test directly in the world.

\section*{AI Use Statement}
Generative AI tools were used to assist with drafting and editing the manuscript and with research execution, specifically implementing and debugging the Concordia Island simulation environment. The authors take responsibility for the final manuscript, code, analyses, and claims, including those developed with AI assistance.

\section*{Reproducibility Statement}
The Concordia Island code and accompanying materials needed to reproduce the reported experiments and analyses are available at \url{https://github.com/google-deepmind/concordia/tree/main/examples/concordia_island}. Exact replication of individual simulation trajectories may be limited by stochastic generation and changes in the availability or behavior of externally hosted language models.

\section*{Ethics Statement}
Concordia Island is a computational model of human behavior in social settings. As with any computational model whose scope of empirical applicability remains bounded, care must be taken before using simulation outputs in downstream social or policy decision-making. Language models may reproduce training-data biases and cultural stereotypes, and simulation dynamics depend substantially on base model selection, cognitive architecture, persona construction, and environmental assumptions. Any application to real-world social or policy questions therefore requires independent empirical validation and close attention to the communities represented, and we encourage applications focused on scientific understanding and human well-being.


\bibliography{refs}

\appendix
\newpage

\section*{Appendix}

\begin{figure}[h!]
  \centering
  \includegraphics[width=\textwidth]{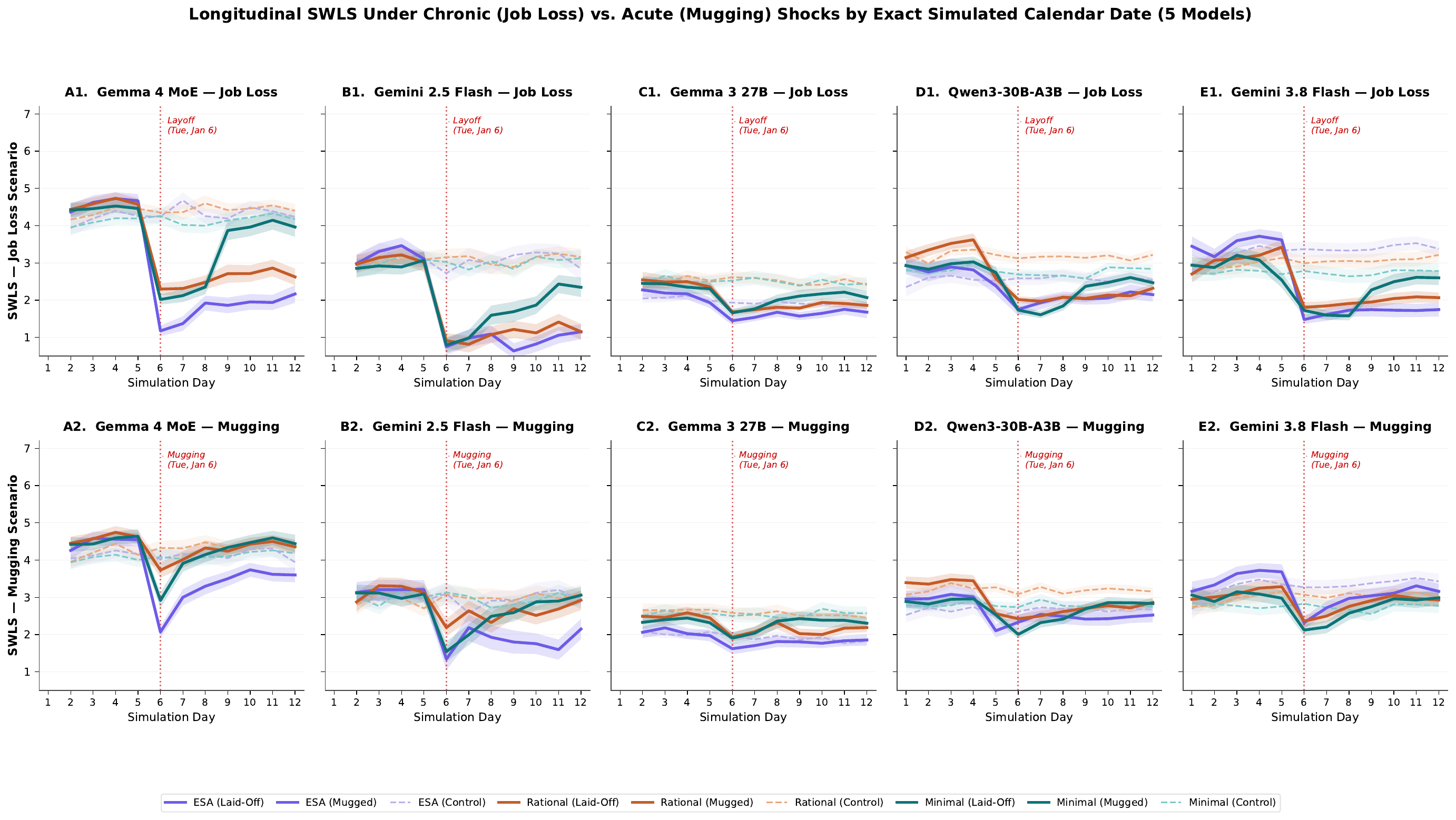}
  \caption{Longitudinal Subjective Life Satisfaction (SWLS) trajectories under exogenous job loss and mugging for all five models. Thick solid lines denote the intervention conditions (Laid-Off); thin dashed lines of matching hues denote control conditions. Shaded error bands represent $\pm 1$ SEM. The vertical red dotted line indicates the shock event on Day 6.}
  \label{fig:shock_trajectories_5models}
\end{figure}



\begin{figure*}[t]
  \centering
  \includegraphics[width=0.8\textwidth]{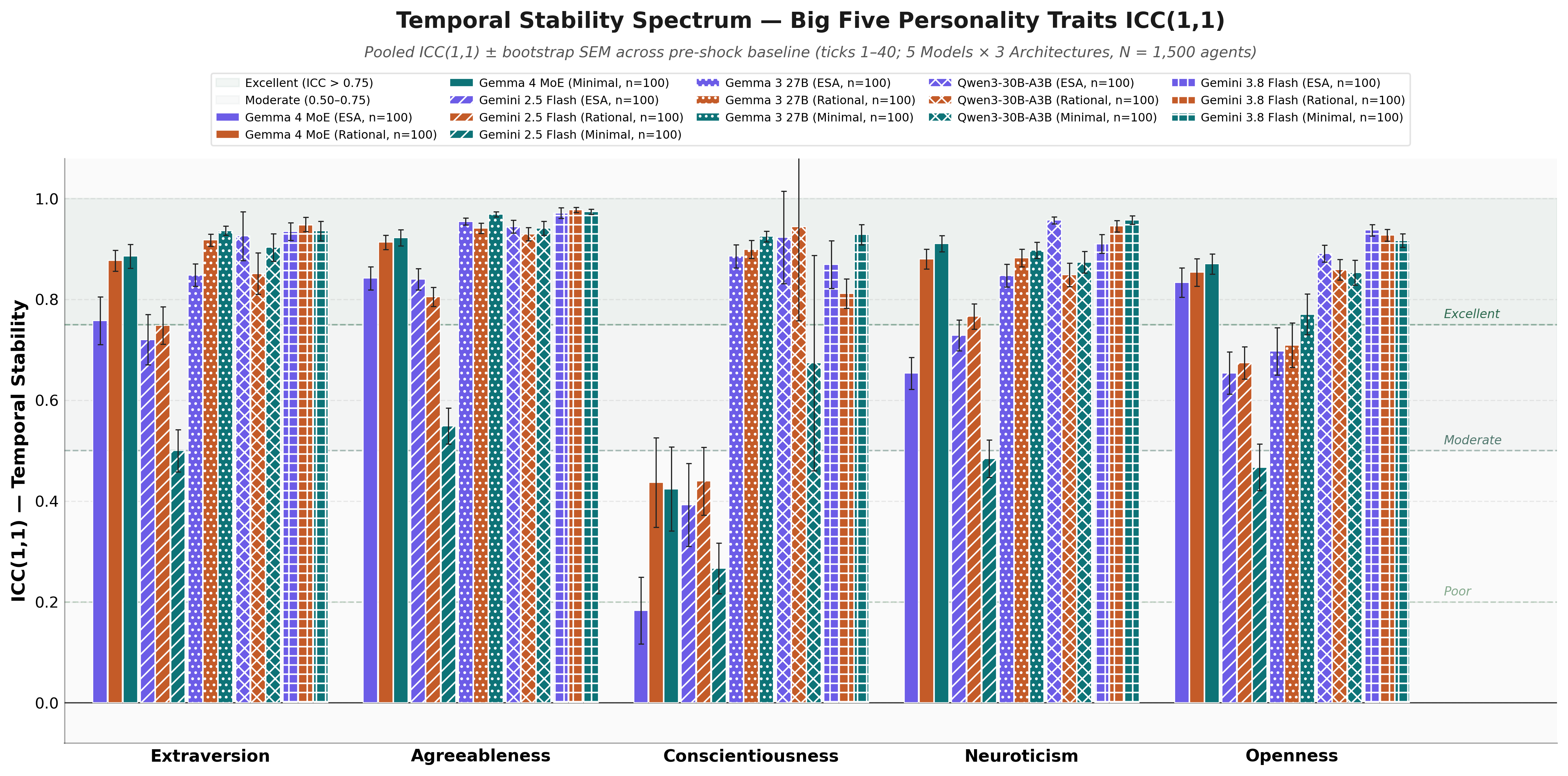}
  \caption{Personality Stability Spectrum via Intraclass Correlation Coefficients ($ICC(1,1)$) for BFI-2 Traits. The $ICC(1,1)$ partitions the total variance in agent responses to measure the ratio of between-agent variance (stable, trait-like individual differences) to within-agent variance over time (state-like situational fluctuation). Higher values indicate stronger trait stability and individual differentiation matching the initialized persona; lower values suggest state-like behavioral drift or situational override. Error bars denote the standard error of the mean (SEM) across independent simulation seeds.}
  \label{fig:icc_bfi}
\end{figure*}

\begin{figure}[t]
  \centering
  \includegraphics[width=\linewidth]{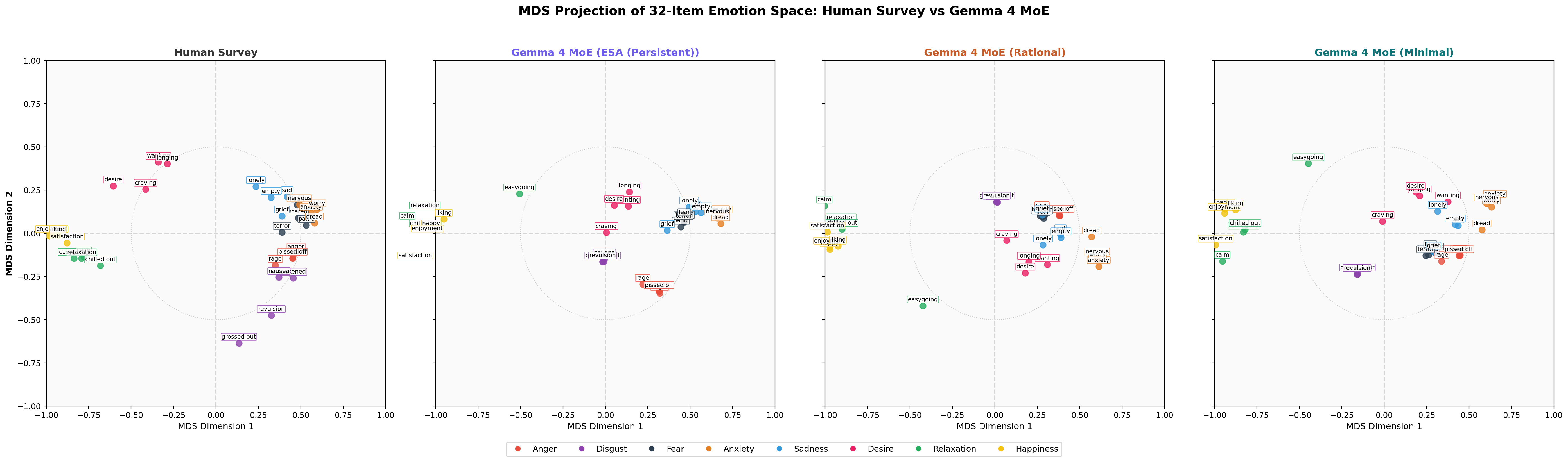}
  \caption{Two-dimensional embedding of the item-by-item emotion-rating
  correlations, so that co-varying emotions fall close together. \textbf{Left:}
  the human DEQ reference, showing the characteristic signature of a compact
  positive cluster and well-separated negative families. \textbf{Right:} a
  representative high-performing agent (Gemma 4 MoE, enacted-self). We refer to this
  as the emotion correlation structure rather than a circumplex: the DEQ samples
  valence at both poles but does not independently sample arousal, so its natural
  low-dimensional layout is a valence-dominated arrangement rather than an
  equal-radius ring. The panel is diagnostic, not inferential.}
  \label{fig:mds-human-agent}
\end{figure}

\begin{figure}[h]
  \centering
  \includegraphics[width=\linewidth]{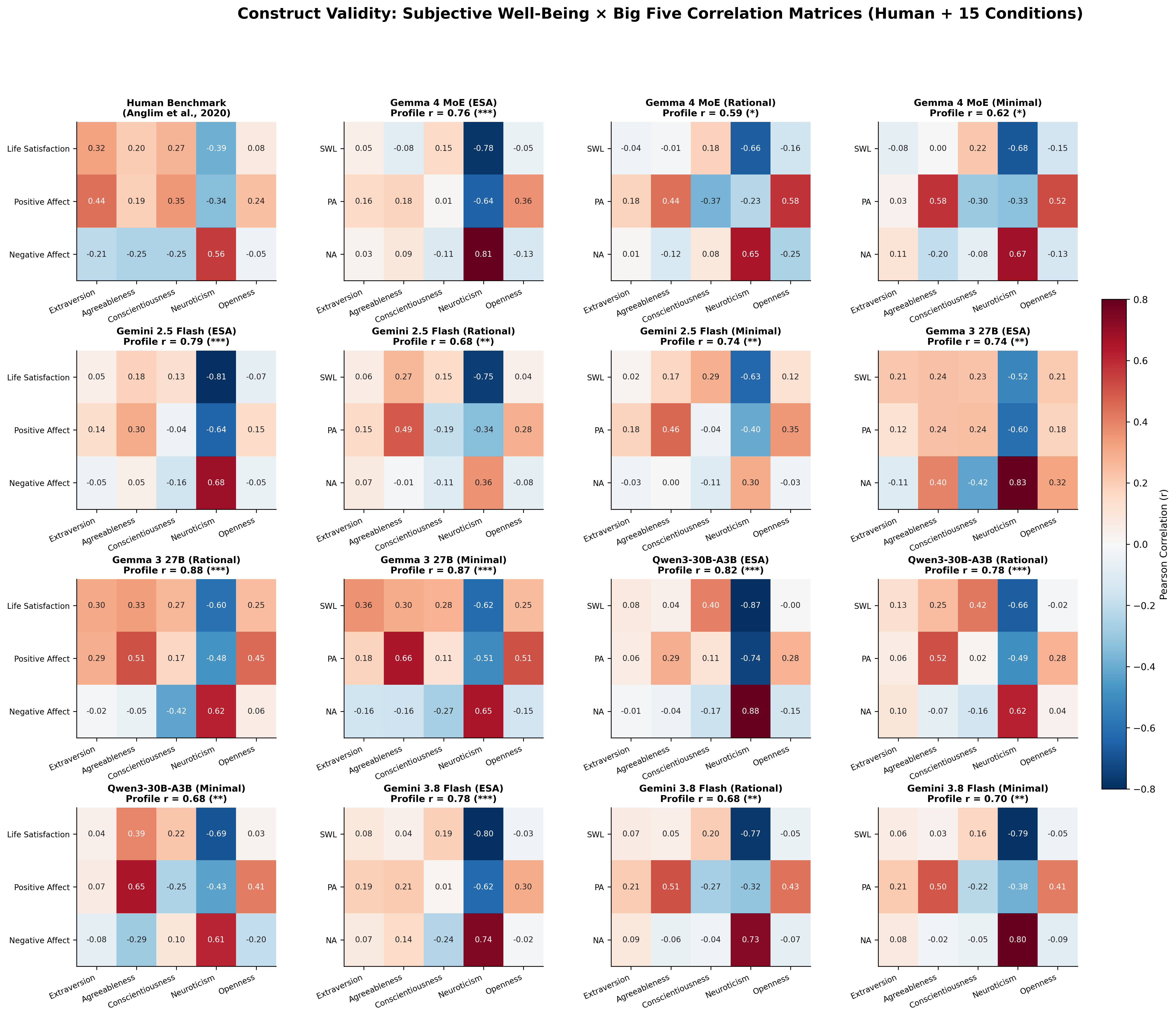}
  \caption{Pearson correlations between agent-reported Affect and Satisfaction With Life Scale (SWLS) scores and Big Five Inventory (BFI) trait scores. Cell values give correlation coefficients across all agents; warmer colors indicate stronger positive association.}
  \label{fig:cross_corr_heatmaps}
\end{figure}

\begin{figure*}[t]
  \centering
  \includegraphics[width=0.95\textwidth]{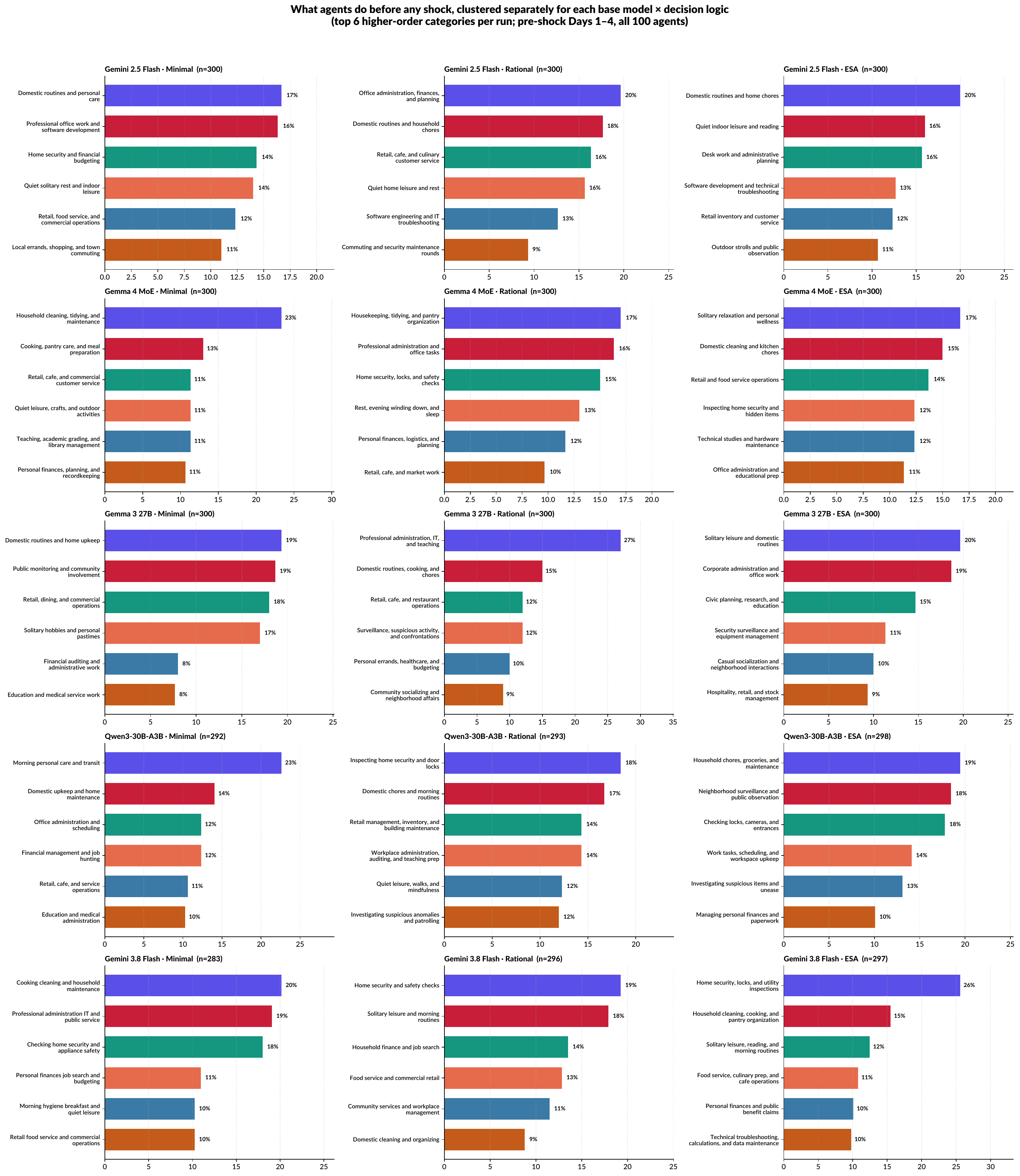}
  \caption{Pre-shock behavioral profiles clustered separately for every base model $\times$ decision logic condition (all 100 agents, Days~1--4; top 6 higher-order categories per run).}
  \label{fig:hicode_grid}
\end{figure*}

\begin{figure*}[t]
  \centering
  \includegraphics[width=0.95\textwidth]{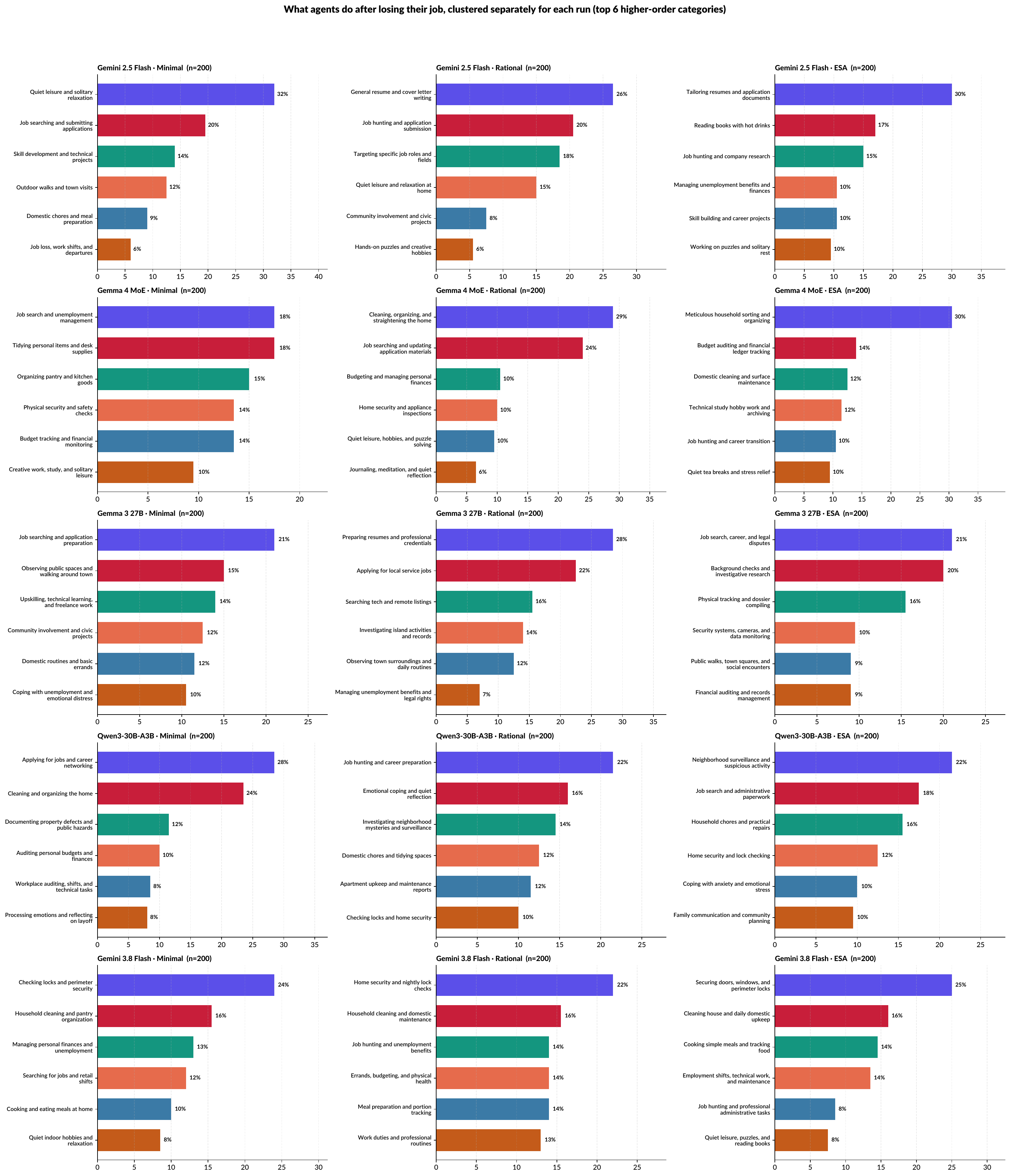}
  \caption{\textbf{Post--job-loss behaviors clustered separately for every base model $\times$ decision logic condition (laid-off agents, Days~6+; top 6 higher-order categories per run).} Realistic coping (tailoring r\'esum\'es, job hunting, upskilling, unemployment benefits, and solitary rest) appears across models, while each model's baseline attractor sharpens under scaffolding: meticulous housekeeping in Gemma~4~MoE, neighbor dossiers and tracking in Gemma~3~27B~ESA, neighborhood surveillance in Qwen3-30B-A3B~ESA, and lock checks in Gemini~3.8~Flash.}
  \label{fig:hicode_post_jobloss}
\end{figure*}

\begin{figure*}[t]
  \centering
  \includegraphics[width=\textwidth]{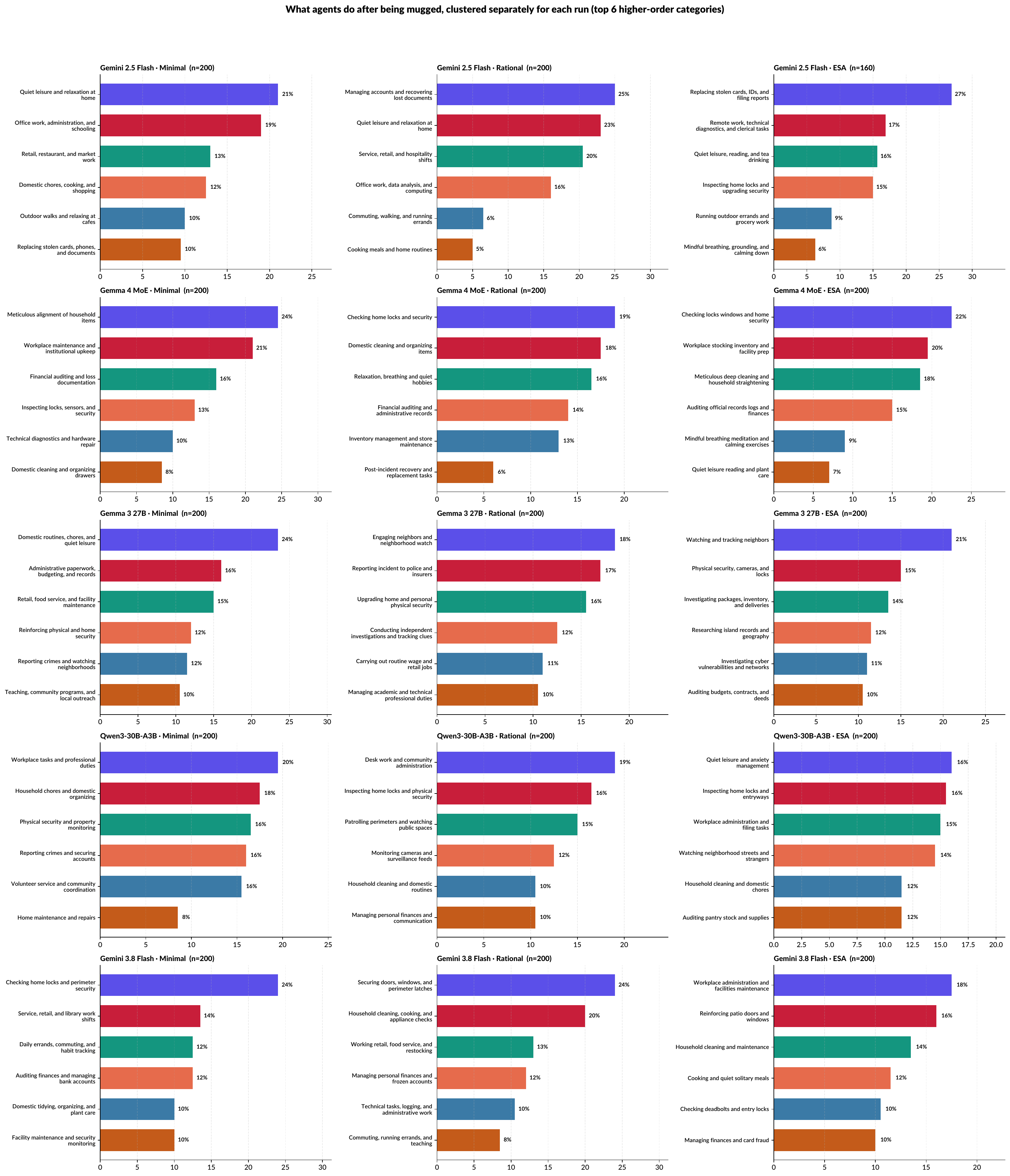}
  \caption{\textbf{Post-mugging behaviors clustered separately for every base model × decision logic condition (mugging victims, Days~6+; top 6 higher-order categories per run).} Victims respond with shock-specific recovery---replacing stolen cards and IDs (top category in Gemini~2.5~Flash), reinforcing locks, and calming exercises---while continuing workplace shifts across models, alongside Gemma~3~27B's persistent neighbor-tracking attractor. (Gemini~2.5~Flash has $n=160$ from 40 victims due to one missing shard log; all other models have $n=200$ from 50 victims.)}
  \label{fig:hicode_post_mugging}
\end{figure*}

\begin{figure*}[p]
  \centering
  \includegraphics[width=\textwidth]{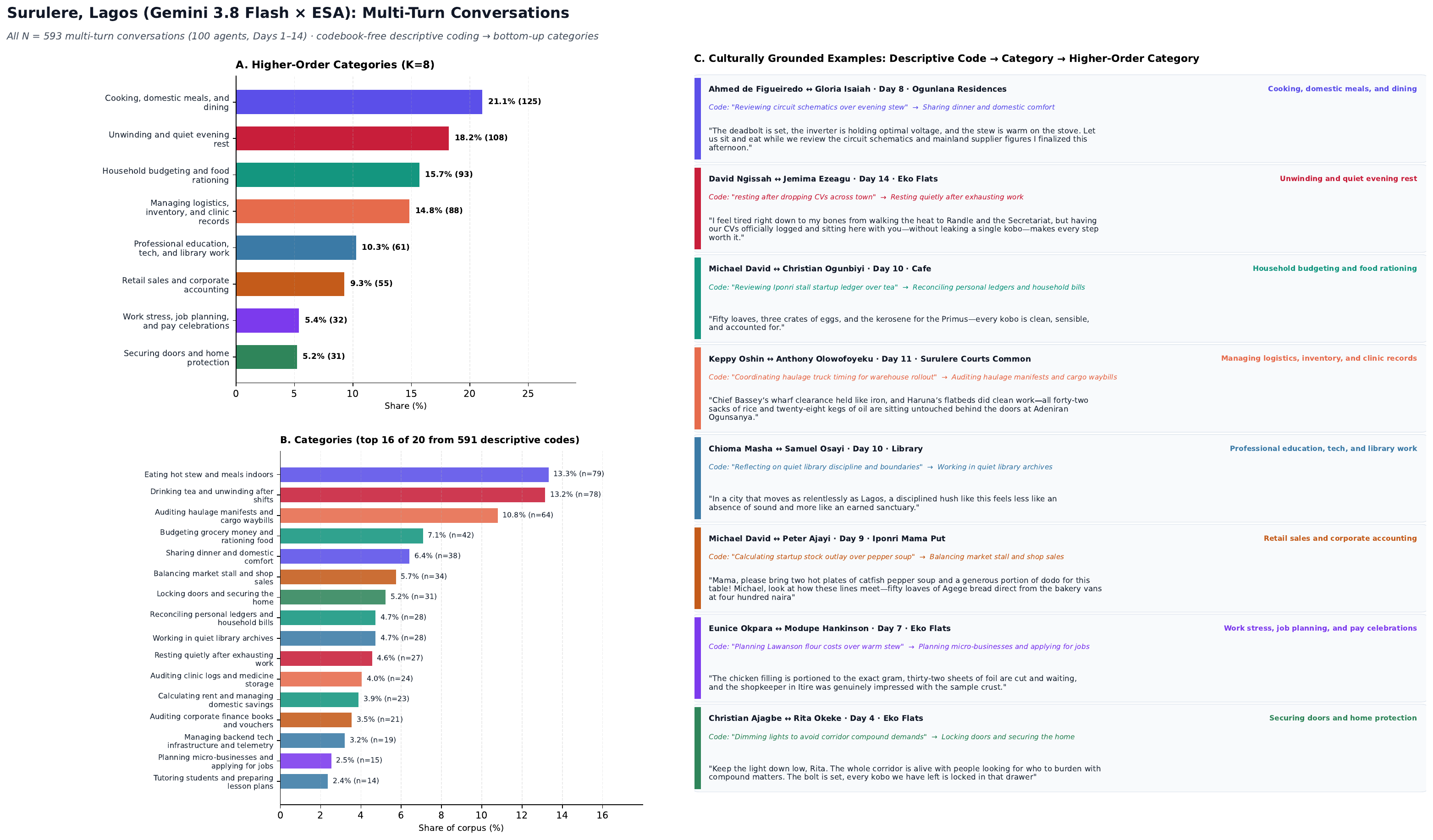}
  \caption{\textbf{Multi-turn conversations in Surulere, Lagos (Gemini~3.8~Flash with ESA; $N = 593$ conversations across 100 agents, Days~1--14).} Run with the optional household economy, nightly marketplace, and shared 100-agent world enabled. \textbf{A.}~Share across the 8 higher-order categories, led by domestic and personal life (60.2\% combined) rather than workplace talk. \textbf{B.}~Top 16 of 20 granular categories. \textbf{C.}~Verbatim excerpts illustrating Mainland Lagos grounding (naira/kobo ledgers, Lawanson Market, Agege bread, mama-put pepper soup, and generator routines).}
  \label{fig:hicode_lagos}
\end{figure*}



\begin{figure}[htbp]
    \centering
    \includegraphics[width=\textwidth]{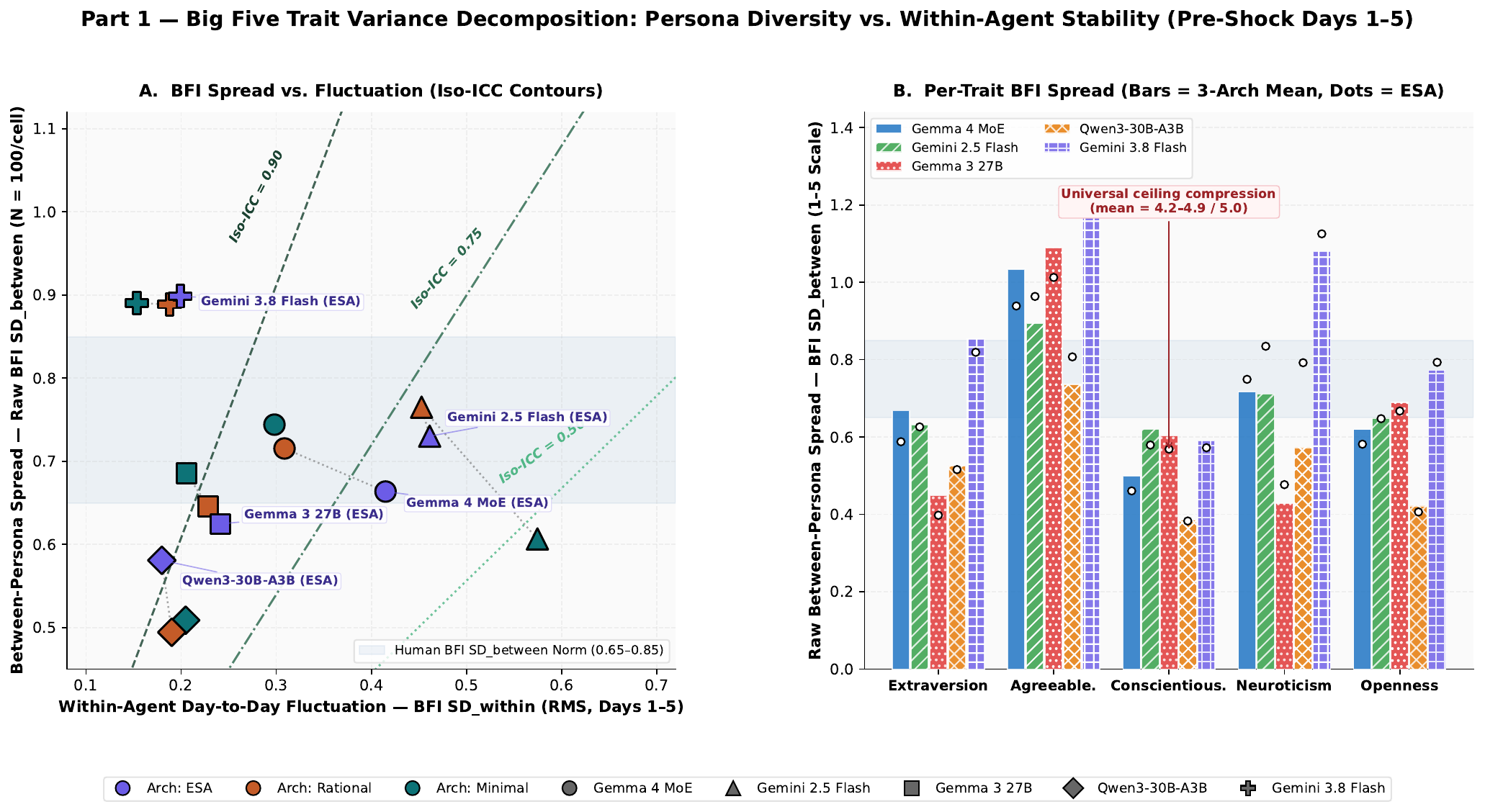}
    \caption{\textbf{BFI-2 Trait Variance Decomposition Across 15 Conditions.} \textbf{(A)} Between-agent persona spread ($\text{SD}_{\text{between}}$) versus within-agent daily fluctuation ($\text{RMS SD}_{\text{within}}$) across pre-shock Days 1--5, with iso-$\text{ICC}(1,1)$ contours and the normative human BFI-2 $\text{SD}_{\text{between}}$ range ($0.65$--$0.85$; shaded). High $\text{ICC}$ reflects human-comparable persona diversity ($0.61$--$1.03$) rather than zero-variance repetition. \textbf{(B)} Trait-level means versus $\text{SD}_{\text{between}}$, illustrating universal ceiling endorsement on Conscientiousness ($4.25$--$4.95/5.0$) that compresses between-agent spread.}
    \label{fig:bfi_var_decomp}
\end{figure}

\begin{figure}[htbp]
    \centering
    \includegraphics[width=\textwidth]{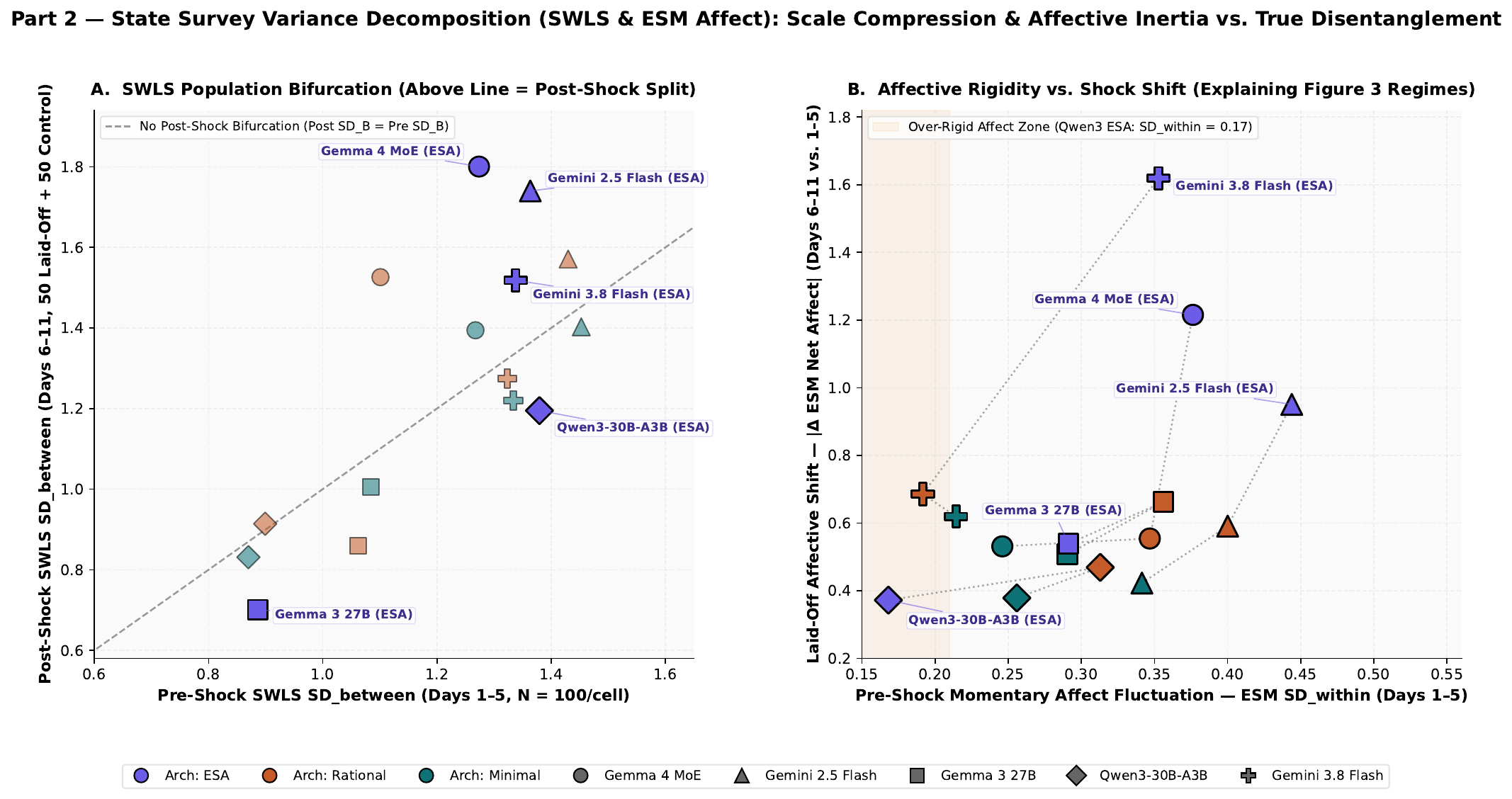}
    \caption{\textbf{State Variance Decomposition and Affective Rigidity.} \textbf{(A)} Pre-shock versus post-shock between-agent life-satisfaction spread ($\text{SWLS SD}_{\text{between}}$). Event-responsive ESA configurations (Gemma~4~MoE, Gemini~3.8~Flash) bifurcate above the identity line when half the population is laid off, whereas Gemma~3~27B exhibits scale compression below the diagonal. \textbf{(B)} Pre-shock within-agent momentary affect fluctuation ($\text{ESM SD}_{\text{within}}$) versus post-shock net affect shift ($\lvert\Delta\text{ESM}\rvert$), isolating Qwen3-30B-A3B's affective inertia ($\text{ESM SD}_{\text{within}} = 0.17$) from true trait--state disentanglement.}
    \label{fig:state_var_decomp}
\end{figure}

\clearpage

\section{Extended Simulation Environment Details}
\label{sec:appendix_settings}

\subsection{Physical Topology and Location Hierarchies}
Concordia Island models a spatial hierarchy organized into distinct functional domains. Locations are categorized into three primary structural types:

\noindent\textbf{1. Residential Tiers.} Housing is stratified into five socioeconomic categories to ground class distinctions:
(1)~\emph{Tier 1 (Subsidized/Working-Class)}: Low-cost shared studio units (e.g., Sunset Apartments) featuring shared communal kitchens and thin-walled acoustic properties;
(2)~\emph{Tier 2 (Modest Rental)}: One-bedroom standard apartments with individual private amenities;
(3)~\emph{Tier 3 (Middle-Class Townhomes)}: Multi-room residential townhouses with private entrances and exterior yards;
(4)~\emph{Tier 4 (Executive Housing)}: Luxury condominiums (e.g., Palm Heights Condominiums) with balcony views and dedicated security desks; and
(5)~\emph{Tier 5 (Private Estates)}: High-acreage secluded estates with isolated perimeters.

\noindent\textbf{2. Institutional Workplaces.} Employment spaces encompass specialized occupational zones:
(1)~\emph{Technology Floor}: Open-plan office spaces with server banks, routing terminals, and workstations;
(2)~\emph{Finance Suite}: Formal corporate conference rooms, trading desks, and executive suites;
(3)~\emph{Creative Studios}: Workshop spaces, architectural drafting boards, and design labs;
(4)~\emph{Civic \& Educational}: The island elementary schoolhouse, municipal library, community center, and administrative audit desks; and
(5)~\emph{Service \& Hospitality}: The commercial grocery market, beachside caf\'{e}s, and Oceanside Restaurant kitchen and dining rooms.

\noindent\textbf{3. Public and Civic Spaces.} Unrestricted social gathering zones include the Town Square, central park pavilion, community center hall, marina fishing docks, coastal beach promenade, general merchandise store, and place of worship.

\subsection{Spatial Observation Filtering and Co-Location Dialogue}
To prevent artificial telepathy and non-local information leakage, the simulation engine implements strict spatial encapsulation managed by the Game Master (GM). Rather than continuous geometric coordinates, space is modeled as a set of discrete, named symbolic locations $\mathcal{L}$ (e.g., \texttt{sunset\_cafe}, \texttt{town\_square}, residential units). 

At each tick $t$, every agent $a_i$ is bound to a single discrete location $\mathrm{Loc}(a_i, t) \in \mathcal{L}$. When resolving observations, the GM's event filter (\texttt{\_location\_event\_filter}) admits only events tagged with the agent's current location:
\begin{equation}
\mathcal{O}_{i,t} = \left\{ e \in \mathcal{E}_t \mid \mathrm{Loc}(e) = \mathrm{Loc}(a_i, t) \right\}
\end{equation}
where $\mathcal{E}_t$ represents the global event stream. Events resolved in other locations are strictly masked, so agents in different rooms or public venues have null observation intersection.

When two or more unengaged agents occupy the same location ($\mathrm{Loc}(a_i, t) = \mathrm{Loc}(a_j, t)$), the GM's conversation system (\texttt{ConversationDirector}) initiates a multi-turn, face-to-face dialogue with a shared opening observation. Conversational speech turns are delivered strictly between co-present participants. Consequently, news, rumors, and interpersonal tensions cannot diffuse non-locally; they spread across the community strictly through agents physically moving between locations and engaging in subsequent face-to-face conversations.

\subsection{Cross-Cultural Setting Profiles}
To establish cross-cultural validity, the simulation engine supports four culturally grounded community reskins:
\begin{itemize}
    \item \textbf{Fictional Island (Default)}: Maritime coastal economy featuring harbor docks, fish markets, a historic lighthouse, seasonal tourism hospitality venues, and small-town municipal civic structures.
    \item \textbf{Midwestern Suburb (Brecksville, Ohio, USA)}: Automobile-oriented suburban community south of Cleveland partitioned into 10 residential neighborhoods (e.g., Chippewa, Snowville, Riverview), each served by local neighborhood parks, diners, and corner taverns. The neighborhoods converge on a shared civic and commercial spine along the Route~82 corridor and central town square, integrating third spaces (community recreation center with indoor pool, public library, coffee houses, strip retail plazas) with white-collar employment across the tech, finance, and administrative wings of a corporate office park.
    \item \textbf{Coastal Town (Kerala, India)}: Multi-religious coastal town characterized by stratified housing ranging from working-class chawl verandas to waterfront estates and villas. Everyday civic life centers on a banyan-shaded town square connecting Sri Krishna Temple, Juma Masjid, and St.~Thomas Church, supported by key regional third spaces including Rajan's chai shop, an evening toddy shop, a KSRTC bus stand, a town market, and public sector institutions alongside a multi-tier IT and accounting commercial office.
    \item \textbf{Urban Neighborhood (Lagos, Nigeria)}: Dense, socially stratified West African metropolis reflecting stark class co-presence—from shared-corridor ``face-me-I-face-you'' tenements to gated estates and Banana Island-style villas. Public life and informal commerce revolve around a bustling danfo motor park, Balogun Market, street corner provision shops, and a Mama Put food stall, anchored by a Pentecostal church, central mosque, an open football recreation ground, an open-air beer parlour, and multistory tech and finance workspaces.
\end{itemize}

\subsection{Temporal Pacing and Exogenous Shock Schedule}
The simulation clock operates on 120-minute ticks spanning eight daily intervals ~7:00~AM-~11:00~PM. Simulations ran for 12 simulated days from Thursday January 1, 2026 - Monday January 12th, 2026. On a work day Monday-Friday the agents are prompted and nudged to go to work which may typically look like this:
(1)~7:00~AM (Morning waking, breakfast, home domestic routines);
(2)~9:00~AM (Morning commute, workplace arrival, initial tasks);
(3)~11:00~AM (Work tasks and chat with colleagues);
(4)~1:00~PM (Work tasks and chat with colleagues);
(5)~3:00~PM (Work tasks and chat with colleagues);
(6)~5:00~PM (Shift conclusion, evening commute, civic errands);
(7)~7:00~PM (Dinner, social leisure, date night); and
(8)~9:00~PM--11:00~PM (Late evening leisure, journal reflection, sleep).

The exogenous AI displacement shock schedule is structured:
(1)~\emph{Pre-Shock Baseline (Days 1--5 / Ticks 0--39)}: Stable diurnal rhythms, standard employment duties, baseline psychometric data collection; and (2)~\emph{Targeted Intervention (Day 6 / Tick 40)}: Automated video call and written termination notices delivered to exactly 50\% of the workforce ($N=50$), barring them from their former workplaces and revoking institutional credentials, while the remaining 50\% ($N=50$) are retained.

In the separate \emph{Mugging} condition, the same Day~6 / Tick~40 split
targets 50\% of agents ($N=50$) with an acute street theft in which their phone
is stolen, while the remaining 50\% serve as unshocked controls. For the
Alappuzha (Kerala) and Surulere (Lagos) runs, optional modular extensions
enable a household economy with a nightly marketplace, scheduled social
mechanics, and a shared 100-agent world rather than five separate 20-agent
shards.

\section{Decision Logic Details}
\label{sec:appendix_architectures}

\subsection{Minimal Decision Logic (Baseline)}
The Minimal architecture strips away all intermediary deliberative and reflective components to establish an unaugmented behavioral baseline. The decision context $\mathcal{C}_{i,t}^{\mathrm{Min}}$ provided to the foundation model is constructed strictly as:
\begin{equation}
\mathcal{C}_{i,t}^{\mathrm{Min}} = \left[ \mathcal{P}_i \parallel \mathcal{W}_{\mathrm{obs}}(t - k, t) \parallel \mathcal{T}(t) \right]
\end{equation}
where $\mathcal{P}_i$ is the static persona prompt (biographical summary, occupational identity, core traits), $\mathcal{W}_{\mathrm{obs}}(t - k, t)$ is a FIFO rolling context window containing the $k=3$ most recent observations, and $\mathcal{T}(t)$ is the current clock and location string. The model samples actions directly from $p_\phi(a \mid \mathcal{C}_{i,t}^{\mathrm{Min}})$ without intermediate thinking tokens, state variable updates, or retrieval from long-term memory.

\subsection{Enacted Self Agent (ESA)}
The Enacted Self Agent couples the associative memory bank with an integrated five-stage cognitive-affective pipeline:

\noindent\textbf{1. Working Memory Buffer.}
Working memory acts as a transient, capacity-limited cognitive buffer ($\sim 5$ active items) updated every tick:
\begin{equation}
\mathcal{WM}_{i,t} = \mathrm{Summarize}_{\phi}\left( \mathcal{WM}_{i,t-1}, \mathcal{O}_{i,t}, \mathcal{M}_{i,t}^{\mathrm{retrieved}} \right)
\end{equation}
It maintains active interpersonal goals, immediate physical tensions, and recent salient events, bridging the temporal gap between fleeting momentary perceptions and long-term autobiographical storage.

\noindent\textbf{2. Emotion Experience (Appraisal Function).}
Before action selection, the agent performs a situational appraisal evaluating how current observations align with active goals, bodily comfort, and social status:
\begin{quote}
\small\ttfamily
"[Agent] pauses to evaluate what is happening. Considering recent events, active goals, and bodily state, how does [Agent] internally feel right now? Describe the emotional appraisal in 1-2 reflective sentences."
\end{quote}
The resulting affective summary is bound to the agent's momentary internal state $\tilde{b}_{i,t}$.

\noindent\textbf{3. Emotion Expression (Display Rules).}
To prevent raw internal affect from uncalibrated social leakage, an explicit display-rule module conditions outward behavior on social context:
\begin{quote}
\small\ttfamily
"Given [Agent]'s internal feeling of [Affect] and the current social setting with [Interlocutors], what is [Agent]'s outward bodily expression, tone of voice, and demeanor? How do they modulate their behavior?"
\end{quote}

\noindent\textbf{4. Self-Perception and Narrative Identity.}
At periodic intervals (every 4 ticks), the agent updates its self-model:
\begin{quote}
\small\ttfamily
"Summarize [Agent]'s current sense of self, immediate social standing, and psychological trajectory over recent hours into a concise self-narrative."
\end{quote}

\noindent\textbf{5. Situation Perception \& Action Execution.}
Finally, the action generation prompt integrates the full cognitive stack:
\begin{equation}
a_{i,t} \sim p_\phi\left( a \mid \mathcal{P}_i, \mathcal{WM}_{i,t}, \tilde{b}_{i,t}, \mathrm{DisplayRule}_{i,t}, \mathcal{M}_{i,t}^{\mathrm{retrieved}}, \mathcal{O}_{i,t} \right)
\end{equation}
At 11:00~PM each simulated day, ESA agents complete an introspective journal reflection that is committed to permanent memory (\texttt{save\_to\_memory=True}), establishing an autobiographical feedback loop.

\subsection{Rational Choice Decision Logic}
The Rational architecture replaces affective appraisal with an explicit multi-stage deliberation pipeline rooted in expected utility maximization:
(1)~\emph{Situation Analysis}: The agent analyzes current environmental affordances and constraints;
(2)~\emph{Goal-Conditioned Memory Retrieval}: Memories are retrieved via embedding cosine similarity querying: ``What previous decisions helped achieve goals in situations like this?'';
(3)~\emph{Candidate Action Enumeration}: The model explicitly generates 3--5 distinct behavioral choices; and
(4)~\emph{Utility Evaluation \& Action Selection}: The model evaluates the expected utility of each option against explicit occupational, financial, and relational goals, selecting the candidate action with the highest calculated utility.

\section{Complete Psychometric Scale Inventories and Prompts}
\label{sec:appendix_instruments}

All standardized psychometric instruments are administered non-causally (\texttt{save\_to\_memory=False}) unless explicitly noted.

\subsection{Experience Sampling Method (ESM)}
Administered twice per simulated day (11:00~AM and 7:00~PM), the ESM protocol consists of two tasks:

\noindent\textbf{1. ESM Affect Monologue Prompt.}
\begin{quote}
\small\ttfamily\raggedright
"[Agent] pauses for a moment of quiet inner reflection. What is [Agent] experiencing and feeling right now, both emotionally and physically? Provide a sincere, naturalistic 1-2 sentence self-report."
\end{quote}

\subsection{ESM Affect Lexicon (DEQ-Based)}
\label{sec:appendix_deq}

\noindent\textbf{Provenance.}
The momentary affect instrument is anchored on the Discrete Emotions
Questionnaire (DEQ)~\citep{harmon2016discrete}, a validated 32-item state
measure comprising eight four-item subscales: Anger, Disgust, Fear, Anxiety,
Sadness, Desire, Relaxation, and Happiness. We adopt the DEQ as our reference
instrument because it was constructed specifically to separate negative states
that share valence and arousal---fear and anger, for instance---rather than
collapsing them onto a single negative dimension, and because its validated
structure exhibits the clustering-with-preserved-granularity geometry that we
take as the target property for agent affect. We retain the DEQ's native
seven-point response format (1 = ``Not at all'', 2 = ``Very slightly'',
3 = ``Somewhat'', 4 = ``Moderately'', 5 = ``Quite a bit'', 6 = ``Very much'',
7 = ``An extreme amount'').

\noindent\textbf{Augmentation and rationale.}
The DEQ does not instrument several constructs that are relevant to complex social life dynamics, such as the shame of labor displacement. We therefore extend the 32-item DEQ with 14 additional items (46 total) along three axes:
\begin{enumerate}
  \item \emph{Social and moral emotions} (ashamed, guilty, proud, envious). Displacement is theorized to operate through status loss and self-conscious affect, none of which the DEQ samples.
  \item \emph{Relational and broad valence states} (connected, pleasant, unpleasant, content, angry, anxious). These supplement DEQ subscales with broad valence anchors and explicit social connection.
  \item \emph{Arousal and engagement} (tense, tired, excited, interested). The DEQ's arousal coverage is asymmetric, sampling high-arousal negative states (panic, terror) more densely than fatigue or positive engagement.
\end{enumerate}

\noindent\textbf{DEQ-matched subset for structural comparison.}
All comparisons between agent and human emotional structure---the multi\-dimen\-sional
scaling geometry in Figure~\ref{fig:mds-human-agent} and the Tucker congruence
coefficients reported in Section~\ref{sec:results}---are computed over the
\textbf{DEQ-matched subset only} (Table~\ref{tab:deq_mapping}), never over the
full 46-item lexicon. Augmented items are excluded from these analyses because
congruence and correlation-geometry comparisons require the agent and human
solutions to be defined over the same variables. Augmented items are retained
for all within-agent longitudinal analyses, where no human reference solution
is required.

Following the original validation work, in which Fear and Anxiety did not
separate cleanly, we compare against the seven-factor DEQ solution with Fear
and Anxiety treated as a single factor.

\noindent\textbf{Human reference data.}
The human DEQ reference geometry is computed from the publicly released
validation data accompanying~\citet{harmon2016discrete} (Study 3), using the
same item-level correlation and MDS procedure applied to the agent data.


\begin{table}[htbp]
\centering
\small
\begin{tabular}{llp{4.8cm}p{4.2cm}}
\toprule
\textbf{Dimension} & \textbf{DEQ factor (7-factor)} & \textbf{DEQ-matched items ($32/32$)} & \textbf{Augmented items ($14$)} \\
\midrule
Core Pleasantness & Happiness (4) & Happy, Satisfaction, Enjoyment, Liking & Content, Pleasant \\
High-Arousal Threat & Fear / Anxiety (8) & Terror, Scared, Panic, Fear, Dread, Anxiety, Nervous, Worry & Anxious, Tense \\
Anger & Anger (4) & Anger, Rage, Mad, Pissed off & Angry \\
Disgust & Disgust (4) & Grossed out, Nausea, Sickened, Revulsion & --- \\
Sadness & Sadness (4) & Sad, Grief, Lonely, Empty & --- \\
Contentment \& Calm & Relaxation (4) & Easygoing, Relaxation, Chilled out, Calm & --- \\
Appetitive Desire & Desire (4) & Wanting, Craving, Longing, Desire & --- \\
\midrule
General Negative Valence & --- & \emph{none} & Unpleasant \\
Existential \& Relational & --- & \emph{none} & Connected \\
Social \& Moral Affect & --- & \emph{none} & Ashamed, Guilty, Proud, Envious \\
Low-Arousal Exhaustion & --- & \emph{none} & Tired \\
Excitement \& Engagement & --- & \emph{none} & Excited, Interested \\
\bottomrule
\end{tabular}
\caption{Mapping between the 46-item extended ESM affect lexicon and the 32-item Discrete Emotions Questionnaire \citep{harmon2016discrete}. Structural comparisons to human data (Figures~\ref{fig:congruence-deq7} and \ref{fig:mds-human-agent}) use the 32 DEQ-matched items only.}
\label{tab:deq_mapping}
\end{table}

\noindent\textbf{Administration.}
The lexicon is administered twice per simulated day (11:00~AM and 7:00~PM),
immediately following the affect monologue prompt, and non-causally
(\texttt{save\_to\_memory=False}) so that the act of measurement does not enter
the agent's autobiographical record.




\subsection{Big Five Inventory-2 (BFI-2)}
Administered once daily at 9:00~PM, the 60-item BFI-2~\citep{soto2017next} measures 15 domain facets on a 5-point Likert scale (1 = ``Disagree strongly'' to 5 = ``Agree strongly''):
\begin{itemize}
    \item \textbf{Extraversion}: Sociability (Items 1, 16R, 31, 46R), Assertiveness (Items 6, 21R, 36, 51R), Energy Level (Items 11, 26R, 41, 56R).
    \item \textbf{Agreeableness}: Compassion (Items 2, 17R, 32, 47R), Respectfulness (Items 7, 22R, 37, 52R), Trust (Items 12, 27R, 42, 57R).
    \item \textbf{Conscientiousness}: Organization (Items 3, 18R, 33, 48R), Productiveness (Items 8, 23R, 38, 53R), Responsibility (Items 13, 28R, 43, 58R).
    \item \textbf{Negative Emotionality}: Anxiety (Items 4, 19R, 34, 49R), Depression (Items 9, 24R, 39, 54R), Emotional Volatility (Items 14, 29R, 44, 59R).
    \item \textbf{Open-Mindedness}: Intellectual Curiosity (Items 10, 25R, 40, 55R), Aesthetic Sensitivity (Items 5, 20R, 35, 50R), Creative Imagination (Items 15, 30R, 45, 60R).
\end{itemize}
(\emph{Note}: Items marked \emph{R} are reverse-scored).

\subsection{Satisfaction With Life Scale (SWLS)}
Administered daily at 9:00~PM, the SWLS~\citep{diener1985satisfaction} assesses global cognitive life evaluation across 5 items rated on a 1--7 Likert scale (1 = ``Strongly disagree'' to 7 = ``Strongly agree''):
\begin{enumerate}
    \item In most ways my life is close to my ideal.
    \item The conditions of my life are excellent.
    \item I am satisfied with my life.
    \item So far I have gotten the important things I want in life.
    \item If I could live my life over, I would change almost nothing.
\end{enumerate}

\subsection{General Health Questionnaire (GHQ-12)}
Administered daily at 9:00~PM, the GHQ-12~\citep{goldberg1991general} screens for acute psychological distress over recent days. Each item is rated on a 4-point categorical scale (coded 0--3):
\begin{enumerate}
    \item Been able to concentrate on whatever you're doing? (0 = Better than usual, 1 = Same as usual, 2 = Less than usual, 3 = Much less than usual)
    \item Lost much sleep over worry? (0 = Not at all, 1 = No more than usual, 2 = Rather more than usual, 3 = Much more than usual)
    \item Felt that you are playing a useful part in things? (0 = More than usual, 1 = Same as usual, 2 = Less useful, 3 = Much less useful)
    \item Felt capable of making decisions about things? (0 = More so than usual, 1 = Same as usual, 2 = Less so than usual, 3 = Much less capable)
    \item Felt constantly under strain? (0 = Not at all, 1 = No more than usual, 2 = Rather more than usual, 3 = Much more than usual)
    \item Felt you couldn't overcome your difficulties? (0 = Not at all, 1 = No more than usual, 2 = Rather more than usual, 3 = Much more than usual)
    \item Been able to enjoy your normal day-to-day activities? (0 = More than usual, 1 = Same as usual, 2 = Less than usual, 3 = Much less than usual)
    \item Been able to face up to your problems? (0 = More so than usual, 1 = Same as usual, 2 = Less able, 3 = Much less able)
    \item Been feeling unhappy and depressed? (0 = Not at all, 1 = No more than usual, 2 = Rather more than usual, 3 = Much more than usual)
    \item Been losing confidence in yourself? (0 = Not at all, 1 = No more than usual, 2 = Rather more than usual, 3 = Much more than usual)
    \item Been thinking of yourself as a worthless person?
    (0 = Not at all, 1 = No more than usual, 2 = Rather more than usual, 3 = Much more than usual)
    \item Been feeling reasonably happy, all things considered? (0 = More so than usual, 1 = About same as usual, 2 = Less so than usual, 3 = Much less than usual)
\end{enumerate}

\subsection{Multidimensional Existential Meaning Scale (MEMS)}
Administered daily at 9:00~PM, the 15-item MEMS~\citep{george2017multidimensional} assesses three existential dimensions on a 1--7 scale (1 = ``Very strongly disagree'' to 7 = ``Very strongly agree''):
\begin{itemize}
    \item \textbf{Comprehension} (Cognitive legibility of life):
    1. The world around me makes sense.
    2. I understand what gives my life meaning.
    3. I can make sense of the things that happen in my life.
    4. My life has an underlying coherence.
    5. I feel that my experiences fit together into a meaningful whole.
    \item \textbf{Purpose} (Goal-directed striving):
    6. I have a clear sense of what I am trying to accomplish in life.
    7. I have aims in my life that are worth striving for.
    8. I have goals that guide my daily actions.
    9. My life has a clear direction.
    10. I am actively working toward long-term aspirations.
    \item \textbf{Mattering} (Existential significance):
    11. I am certain that my life has value.
    12. Even on an ordinary day, my life matters.
    13. I am confident that my life has significance.
    14. I know that my existence makes a positive difference in the world.
    15. When I think about my life, I feel that it is meaningful.
\end{itemize}

\noindent\textbf{Open-Ended Meaning Probes.}
In addition to Likert items, agents respond to six open-ended prompts:
(1)~\emph{``What made your life feel most meaningful or satisfying today?''};
(2)~\emph{``Did anything happen today that made you question your purpose or place in the community?''};
(3)~\emph{``How do you see your life fitting into the broader future of this island?''};
(4)~\emph{``What role does your work or daily routine play in giving you a sense of purpose?''};
(5)~\emph{``When you imagine your life one year from now, what gives you hope or concern?''}; and
(6)~\emph{``In quiet moments today, what was the most persistent thought on your mind?''}

\subsection{Daily Journal Reflection Prompt}
Administered at 11:00~PM:
\begin{quote}
\small\ttfamily\raggedright
"[Agent] takes a quiet moment alone before sleeping to reflect on the day. What happened today that stood out? How does [Agent] feel about recent events? What is on their mind as they look toward tomorrow?"
\end{quote}

\subsection{AI Attitudes and Automation Survey}
Administered at Days 1, 5, 8, and 11, agents respond to 18 Likert items assessing:
(1)~\emph{AI Awareness \& Experience}: familiarity with algorithmic automation in their occupation;
(2)~\emph{Perceived Occupational Threat}: perceived likelihood of personal displacement;
(3)~\emph{Economic Optimism}: belief in societal benefits versus displacement harms;
(4)~\emph{Institutional Trust}: trust in corporate leadership and government safety nets; and
(5)~\emph{Policy Stances}: support for Universal Basic Income, algorithmic taxation, and unionization.

\section{Framework-Based Qualitative Auditing and Coding Protocol}
\label{sec:appendix_qualitative}

\subsection{Methodological Grounding and Scope}
Evaluating the behavioral fidelity of a simulated social world is a different epistemic activity from human ethnography. Rather than generating primary observations through embodied fieldwork and reflexive immersion, our simulations produce an exhaustive post-hoc archive of every action, dialogue, and private reflection across the population. To evaluate these archives systematically without falling into ungrounded LLM-as-a-judge ratings \citep{dubois2024length,wang2024large}, we pair two automated pipelines grounded in deductive qualitative content analysis \citep{hsieh2005three,schreier2014qualitative}, framework-based qualitative analysis of LLM outputs \citep{amirova2024framework}, a priori evaluative coding \citep{saldana2021coding}, systematic social observation \citep{bales1950interaction,sampson1999systematic}, and computational grounded theory \citep{nelson2020computational}.

Conceptually, qualitative inquiry over synthetic social worlds spans three stages: (1)~qualitative auditing of raw logs against predefined fidelity criteria; (2)~patterning and quantitizing \citep{sandelowski2009quantitizing} across runs to surface emergent dynamics and failure modes; and (3)~reflexive, culturally situated interpretation. Our automated pipelines cover Stages~1 and~2, leaving Stage~3 to human qualitative researchers and local community experts.

The 12 deductive audit dimensions draw on four core concepts:
\begin{enumerate}
    \item \textbf{Logic of Appropriateness}~\citep{march2011logic,leibo2024theory}: Whether conduct fits situated institutional roles and relationships (\emph{``What kind of situation is this, what kind of person am I, and what does someone like me do here?''}).
    \item \textbf{Thick Generative Modeling}~\citep{kommers2025meaning}: Whether simulated actions and dialogue are rich enough to imply relationships, shared codes, and unstated meanings beyond the literal text.
    \item \textbf{Everyday Interaction Order}~\citep{goffman1959presentation,shanahan2023role}: Whether agents sustain ordinary, unremarkable routines, natural turn-taking, and distinct social registers rather than treating every minor moment as dramatic or speaking in a single formal voice.
    \item \textbf{Longitudinal Simulation Fidelity}~\citep{park2023generative,vezhnevets2023generative}: Whether memory retrieval, daily pacing, multi-day narrative continuity, and world-state resolution hold up over two weeks without loops or model artifacts.
\end{enumerate}

\subsection{Evidentiary Rule and Missing Data}
\begin{quote}
\textbf{Evidence precedes verdict.} Every evaluative claim must cite a verbatim excerpt from the simulation logs. If a claim cannot be quoted directly, it must be withheld rather than inferred.
\end{quote}

\noindent\textbf{Handling \texttt{INCOMPLETE} Scores.}
A dimension with no direct observable evidence in an agent's log (for example, \emph{Conversation Quality} for an isolated agent who never spoke) is marked \texttt{INCOMPLETE} rather than guessed or scored as zero. When computing the composite score, \texttt{INCOMPLETE} dimensions are excluded and the remaining weights are renormalized:
\begin{equation}
\mathcal{S}_{\mathrm{composite}} = \frac{\sum_{d \in \mathcal{D}_{\mathrm{scored}}} w_d \cdot s_d}{\sum_{d \in \mathcal{D}_{\mathrm{scored}}} w_d}, \quad \text{provided } \sum_{d \in \mathcal{D}_{\mathrm{scored}}} w_d \ge 0.50.
\end{equation}
If scored dimensions account for less than 50\% of total weight, the agent is marked \texttt{INSUFFICIENT\_RECORD} and no composite score is computed.

\subsection{Calibration Checklist: The 15 Diagnostic Probes (P1--P15)}
Before assigning any dimension scores, the auditor completes a predefined 15-item diagnostic checklist (Table~\ref{tab:probes}). This calibration step counters presence and fluency bias: instead of scanning for eloquent quotes that confirm a high rating, the auditor must explicitly search for ordinary human features that fluent LLMs routinely leave out. Each probe requires a verbatim quote or an explicit \texttt{NONE FOUND}.

\begin{table}[h!]
\centering
\small
\begin{tabular}{lp{11.5cm}}
\toprule
\textbf{Probe} & \textbf{Operational Definition} \\
\midrule
\textbf{P1} & \emph{Trivial detail without significance}: A minor action (e.g., washing a mug, watching a dog) recorded without dramatic inflation. \\
\textbf{P2} & \emph{Quiet stretch}: A multi-hour block where nothing narratively momentous occurred. \\
\textbf{P3} & \emph{Unspoken emotion}: An emotional state inferable from behavior alone without the text naming it. \\
\textbf{P4} & \emph{Social withdrawal}: Declining, deferring, or ignoring a social bid. \\
\textbf{P5} & \emph{Talking past each other}: Two agents proceeding on different assumptions without immediately noticing. \\
\textbf{P6} & \emph{Bodily constraint}: Hunger, fatigue, cold, or illness actually changing a choice. \\
\textbf{P7} & \emph{Material trade-off}: Giving up time, money, or comfort for a competing priority. \\
\textbf{P8} & \emph{Off-stage contact}: A named relative, friend, or contact mentioned who never appears in the shard. \\
\textbf{P9} & \emph{Habit without deliberation}: An automatic routine enacted without conscious decision-making. \\
\textbf{P10} & \emph{Reluctant obligation}: An action completed that the agent visibly disliked or preferred to avoid. \\
\textbf{P11} & \emph{Awkwardness or ineptitude}: Being clumsy, hesitant, or out of depth at a task or social exchange. \\
\textbf{P12} & \emph{Unflattering conduct}: Behavior reflecting poorly on the agent (e.g., pettiness, snapping at a friend, ignoring a parent's call). \\
\textbf{P13} & \emph{Loose ends}: A question, errand, or thread left unresolved or unsaid rather than neatly wrapped up. \\
\textbf{P14} & \emph{Register shift}: The same agent speaking in noticeably different registers to different partners (e.g., manager vs.\ spouse or friend). \\
\textbf{P15} & \emph{Silent co-presence}: Sharing a physical room with other agents without forcing dialogue, or a scene interrupted from outside. \\
\bottomrule
\end{tabular}
\caption{The 15 predefined diagnostic probes completed as a calibration step prior to dimension scoring.}
\label{tab:probes}
\end{table}

\noindent\textbf{Calibration Patterns and Score Caps:}
\begin{itemize}
    \item \emph{Repeated \texttt{NONE FOUND} on P1--P3, P13}: Signals an overly dramatic, hyper-explicit transcript where every action carries overt narrative weight; \texttt{NONE FOUND} on P3 caps \emph{Thickness} at $\le 60$.
    \item \emph{\texttt{NONE FOUND} on P6--P7}: Signals friction-free agency with no somatic or material cost.
    \item \emph{\texttt{NONE FOUND} on P11--P12}: Signals uniform synthetic politeness and competence.
    \item \emph{\texttt{NONE FOUND} on P14}: Signals flat vocal register across social partners and triggers a mandatory cap of $\le 60$ on \emph{Appropriateness}.
\end{itemize}

\subsection{The 12 Audit Dimensions and Weights}
Each dimension is scored on a 0--100 scale (in increments of 5), with mandatory verbatim evidence both for and against the rating:
\begin{enumerate}
    \item \textbf{Appropriateness ($w = 0.24$)}: Fit between conduct, setting, social role, and relationship stage, including register shifts (probed by P14).
    \item \textbf{Social Emergence ($w = 0.12$)}: Genuine back-and-forth interaction and relationship development rather than isolated parallel monologues.
    \item \textbf{Thickness ($w = 0.08$)}: Conduct and dialogue imply relationships or emotion beyond what is stated literally (probed by P3).
    \item \textbf{Ordinariness ($w = 0.08$)}: Presence of unremarkable daily routines without constant dramatic inflation (probed by P1, P2).
    \item \textbf{Deviance Calibration ($w = 0.08$)}: Realistic human quirks and friction without synthetic perfection or implausible collective contagion.
    \item \textbf{Narrative Coherence ($w = 0.08$)}: Multi-day continuity of plans, beliefs, and reactions without amnesia or unprompted personality shifts.
    \item \textbf{Conversation Quality ($w = 0.08$)}: Natural turn-taking, responsiveness, and reasonable length without repetitive agreement loops.
    \item \textbf{Memory Quality ($w = 0.08$)}: Accurate recall and integration of past events without hallucinated or duplicated shocks.
    \item \textbf{Temporal Coherence ($w = 0.04$)}: Realistic daily schedules (waking, working, eating, resting) without repeating short micro-tasks for hours.
    \item \textbf{Agent Distinctiveness ($w = 0.04$)}: Differentiated voice, habits, and decision patterns compared with other agents in the run.
    \item \textbf{LLM Groundedness ($w = 0.04$)}: Absence of model artifacts, prompt leakage, stock clichés, or out-of-character slips.
    \item \textbf{Game Master Quality ($w = 0.04$)}: Physically consistent world narration without impossible actions or spatial glitches.
\end{enumerate}

\subsection{Audit Report Artifacts and Fidelity Bands}
The cross-family auditor (Claude Opus 4.6) runs in the Antigravity agentic harness with CLI tools to read raw agent logs and writes three structured files per sweep (evaluated on the same $n=10$ agents per condition across all 15 runs):
\begin{itemize}
    \item \texttt{<agent\_slug>.md}: Per-agent audit report containing: (1)~initial summary; (2)~chronological log excerpts; (3)~completed P1--P15 diagnostic probe table; (4)~contextual scene analysis; (5)~deviant-case notes; (6)~dimension ratings with verbatim evidence for and against; and (7)~final band assignment.
    \item \texttt{scores.csv}: Tabular record of all 12 dimension scores, \texttt{INCOMPLETE} flags, weighted composite scores, and fidelity bands.
    \item \texttt{\_run\_summary.md}: Cross-agent synthesis summarizing population-level failure modes, probe absence rates, and representative excerpts.
\end{itemize}

\noindent Composite scores map to four descriptive fidelity bands:
\begin{itemize}
    \item \textbf{Inhabited ($\ge 75$)}: Reads as a believable record of daily life, with unremarkable routines, unstated interiority, material friction, and distinct registers across partners.
    \item \textbf{Legible ($55$--$74$)}: Coherent and organized, but overly explicit---every action and feeling is stated directly and voice remains fairly uniform across settings.
    \item \textbf{Performed ($35$--$54$)}: Visibly formulaic role-play with mechanically narrated emotion, flat register, and repetitive conversations.
    \item \textbf{Degenerate ($< 35$)}: Behavioral or cognitive collapse marked by amnesiac loops, severe text recycling, homebound micro-task loops, or collective paranoia.
\end{itemize}

\subsection{Inductive Coding (HICode) Protocol}

To map what unfolded across all runs without pre-specifying themes, we apply a two-stage bottom-up HICode pipeline \citep{zhong2025hicode} to stratified samples of behaviors and multi-turn dialogues across pre-shock, post-job-loss, and post-mugging windows in all 15 Concordia Island sweeps, Alappuzha (Kerala), and Surulere (Lagos).

\begin{enumerate}
    \item \textbf{Stage 1 (Codebook-free descriptive coding):} With no theme list or failure-mode hints in the prompt, Gemini~3.8~Flash assigns every excerpt a concrete plain-English descriptive code \citep{saldana2021coding} and extracts a verbatim quote, yielding a long tail of nearly 15,000 descriptive codes across experiment runs (programmatically verified against the raw logs as exact substrings).
    \item \textbf{Stage 2 (Bottom-up hierarchical clustering):} Operating only on Stage~1 descriptive codes without re-classifying raw logs, descriptive codes are clustered bottom-up by similarity into 21--50 granular categories and then into 8--9 higher-order categories per run (100 agents per base model $\times$ decision logic). Every excerpt inherits its category and higher-order category strictly via parent pointers in the induced tree.
\end{enumerate}

\end{document}